\documentclass[letterpaper]{article} 
\usepackage{aaai2027}  
\usepackage[hyphens]{url}  
\usepackage{graphicx} 
\usepackage{natbib}  
\usepackage{caption} 
\usepackage{algorithm}
\usepackage{algorithmic}

\usepackage{newfloat}
\usepackage{listings}
\DeclareCaptionStyle{ruled}{labelfont=normalfont,labelsep=colon,strut=off} 
\floatstyle{ruled}
\newfloat{listing}{tb}{lst}{}
\floatname{listing}{Listing}

\usepackage{booktabs}

\usepackage{amsmath, amssymb, amsfonts}
\usepackage{amsthm}

\theoremstyle{plain}
\newtheorem{theorem}{Theorem}

\newtheorem{lemma}[theorem]{Lemma}
\newtheorem{corollary}[theorem]{Corollary}
\theoremstyle{definition}
\newtheorem{definition}[theorem]{Definition}

\theoremstyle{remark}

\title{Differential Privacy for Measurement Error Models with Binary Response}
\author{
    Xinyu Zhao\textsuperscript{\rm 1}\equalcontrib,  
    Jiaying Zhu\textsuperscript{\rm 2}\equalcontrib,
    Wangli Xu\textsuperscript{\rm 1}\corresponding,
    Yeqing Zhou\textsuperscript{\rm 2}\corresponding
}
\affiliations {
    \textsuperscript{\rm 1}Renmin University of China\\
    \textsuperscript{\rm 2}Tongji University\\
    zhaoxinyu.shelly@ruc.edu.cn, 2250008@tongji.edu.cn, wlxu@ruc.edu.cn, zhouyeqing@tongji.edu.cn
}

\usepackage{enumitem}
\usepackage{bm}
\usepackage{subcaption}
\newcommand{\E}{\mathbb E}

\newcommand{\op}{o_{\mathbb P}}
\theoremstyle{plain}
\newtheorem*{restatedmonotonicity}{Lemma~\ref{boundary}}
\newtheorem*{restatedoptimal}{Theorem~\ref{optimal RR params}}
\newtheorem*{restatedinference}{Theorem~\ref{thm:asymptotic_normality}}

\begin{document}

\maketitle

\begin{abstract}
Generalized linear models are widely employed to analyze binary response data. In practice, such data may be affected by privacy induced perturbation in the response and additive measurement error in the covariates. Existing literature has primarily examined these issues separately, focusing either on perturbation in the response or on measurement error in the covariates. To bridge this gap, we propose a likelihood based estimation framework that simultaneously corrects biases introduced by both sources of perturbation. We establish the asymptotic properties of the resulting estimators and develop valid inference procedures. Moreover, we rigorously quantify the trade off between statistical efficiency and differential privacy protection. The performance of the proposed method is demonstrated through comprehensive simulations and a real data case study.
\end{abstract}


\section{Introduction}
Modeling binary response variables is fundamental in applications such as social surveys, medical studies, and financial risk analysis. A central goal is to quantify how covariates affect binary outcomes, which is commonly addressed using generalized linear models (GLMs).
Since their introduction by \citet{nelder1972generalized}, GLMs have been extensively studied, including model checking \citep{stute2002model}, model averaging \citep{zhang2016optimal}, fairness criteria \citep{do2022fair}, and diagnostic methods \citep{Liu03072025}.

In many applications, privacy concerns may compromise the collection of binary responses, leading to inaccurate responses or data unavailability. The randomized response technique \citep{warner1965randomized} protects privacy by perturbing individual responses and has been widely used in studies of sensitive topics, including academic cheating \citep{jann2012asking}, voter behavior \citep{rosenfeld2016empirical}, citizenship \citep{brown2018understanding}, and abortion \citep{yan2021consequences}. A key methodological question is how much perturbation is needed to meet privacy requirements. Differential privacy (DP), formalized by \citet{dwork2006calibrating}, provides a rigorous framework for quantifying privacy protection. For binary data, \citet{kairouz2016extremal} studied optimal local DP mechanisms, \citet{holohan2017optimal} derived optimal closed-form randomized response mechanisms under DP, and \citet{zhang2025differentially} investigated optimal label DP mechanisms for GLMs with binary randomized responses.

In addition to perturbation in responses, covariates may also suffer from measurement error in fields such as medicine, epidemiology, and economic surveys.
With validation data or repeated measurements, the measurement error covariance can be estimated using methods such as SIMEX method \cite{cook1994simulation}, partial replication \cite{liang1999estimation}, and related extensions \cite{kuchenhoff2006general,Nghiem2019simselex}. 
For GLMs with covariate measurement error, existing studies include estimation via regression calibration, the SIMEX method \citep{carroll1996asymptotics,wang1998bias,carroll2006measurement}, distribution-free consistent estimation \citep{li2004robust}, Bayesian and regression calibration approaches \citep{bartlett2018bayesian}, and inference with noisy high dimensional covariates \citep{jiang2023high}. Since replicate measurements are often unavailable, \citet{luo2025penalization,Luo03072025} developed a bootstrap approach to estimate the unknown measurement error covariance without replicates.

While existing literature has separately examined privacy-induced perturbation in responses and additive measurement error in covariates, they may coexist in practice.
However, to the best of our knowledge, no existing work has simultaneously addressed these two sources of data imperfection. We study their joint effect in binary regression. Our main contributions are as follows:
\begin{itemize}
    \item We develop a unified GLM framework for perturbed binary responses with additive covariate measurement error. We propose a likelihood-based estimation procedure, establish asymptotic properties, and construct confidence intervals.
    \item We analyze the randomized response mechanism under R\'{e}nyi DP, which provides tighter privacy loss calculation and more refined privacy quantification than $(\varepsilon,\delta)$-DP. For unknown measurement
    error covariance, we also investigate bootstrap approach
    as a working approximation when replicate measurements
    are unavailable.
    \item We quantify the trade-off between statistical efficiency and privacy protection induced by the perturbation degree. The proposed method is evaluated through comprehensive simulations and a semi-synthetic analysis using the German credit dataset.
\end{itemize}

\section{Estimation for Binary Response Models}

\subsection{Binary Randomized Response Models}
\label{sec:binary RR models}
Let $\mathcal{D}_n^* = \{(\boldsymbol{X}_i^*, Y_i^*)\}_{i=1}^n$ be independent and identically distributed (i.i.d.) copies of random vector $(\boldsymbol{X}^*, Y^*)$. We assume that the response $Y_i^*$ is generated from a binary response model:
\begin{equation} \label{model}
	\mathbb{P}\left(Y_i^*=1 \mid \boldsymbol{X}^*_i\right) = G(\boldsymbol{\beta}_*^{\top} \boldsymbol{X}^*_i),
\end{equation}
where $\boldsymbol{X}^*_i \in \mathbb{R}^d$ denotes the covariate vector, $Y_i^* \in \{0,1\}$ is the response, and $\boldsymbol{\beta}_*$ is the parameter vector. 
The link function $G(\cdot)$ is assumed to be monotonic and differentiable. 
The model defined in  \eqref{model} includes various binary regression frameworks depending on the choice of the link function $G(\cdot)$. Examples include logistic regression with $G(z) = e^z/(1 + e^z)$, Cauchy regression with $G(z) = \pi^{-1}\arctan(z) + 1/2$, and probit regression with $G(z) = \Phi(z)$, where $\Phi(\cdot)$ is the standard normal cumulative distribution function.

If the data $(\boldsymbol{X}_i^*, Y_i^*)$ are fully observed, we compute the likelihood function based on the observed data $\mathcal{D}_n^*$ and the model in \eqref{model}, and obtain the maximum likelihood estimate of the parameter $\boldsymbol{\beta}_*$. In our study, rather than observing the true variables $(\boldsymbol{X}_i^*, Y_i^*)$, we observe $(\boldsymbol{X}_i, Y_i)$. The covariate $\boldsymbol{X}_i$ is subject to additive measurement error. $\boldsymbol{X}_i=\boldsymbol{X}^*_i+\boldsymbol{U}_i$, where $\boldsymbol{U}_i$ is independent of $(\boldsymbol{X}^*_i,Y^*_i)$.
The response $Y_i$ constitutes a privatized label. 
The sensitive true binary labels $Y_i^* \in \{0, 1\}$ are perturbed via a randomized response mechanism to ensure privacy. We let $p_{00} := \mathbb{P}(Y_i = 0 \mid Y_i^* = 0)$ and $p_{11} := \mathbb{P}(Y_i = 1 \mid Y_i^* = 1)$ denote the probabilities that the mechanism correctly reports the true labels 0 and 1, respectively. Therefore, the probabilistic mapping from the  label $Y_i^*$ to the observed label $Y_i$ can be characterized by a $2 \times 2 $ transition matrix $ \boldsymbol{P}$, defined as  
\begin{equation} \label{P_matrix}
	\boldsymbol{P} = \begin{pmatrix}
		p_{00} & p_{01} \\
		p_{10} & p_{11}
	\end{pmatrix} 
	= \begin{pmatrix} 
		p_{00} & 1-p_{00} \\
		1-p_{11} & p_{11}
	\end{pmatrix},
\end{equation}

To ensure the identifiability of the model and the validity of the subsequent likelihood derivation, we impose the condition $p_{11} > p_{01}$, equivalently $p_{00} + p_{11} > 1$, which guarantees that the randomized response mechanism retains informative signals about the true labels. Furthermore, we make the following conditional independence assumption: 
$\mathbb{P}(Y_i=y\mid Y_i^*,\boldsymbol{X}_i^*,\boldsymbol{X}_i)
=\mathbb{P}(Y_i=y\mid Y_i^*).$
It implies that the randomization mechanism depends exclusively on the true label $Y_i^*$ and is independent of the covariates and the measurement error mechanism. 

Let $d$ denote the dimension of the model and \(\Theta\subset\mathbb R^d\) be the parameter space. To estimate the parameter $\boldsymbol{\beta}_*$ in model \eqref{model}, we construct the average log-likelihood function based on the observed dataset $\mathcal{D}_n = \{(\boldsymbol{X}_i, Y_i)\}_{i=1}^n$ as:
\begin{equation} \label{log_likelihood}
\ell_n(\boldsymbol{\beta}) =\frac{1}{n} \sum_{i=1}^n \left\{ Y_i \log p_i(\boldsymbol{\beta}) + (1-Y_i) \log (1-p_i(\boldsymbol{\beta})) \right\},
\end{equation}
where $\boldsymbol{\beta} \in \Theta$ and $p_i(\boldsymbol{\beta}) := \mathbb{P}(Y_i=1 \mid \boldsymbol{X}_i) = \mathbb{E}(\mathbb{P}\left(Y_i=1 \mid \boldsymbol{X}_i^*\right) \mid \boldsymbol{X}_i)$ denotes the marginal probability of observing $Y_i=1$ given the observed covariate $\boldsymbol{X}_i$. By the law of total expectation and the independence assumption, we can expand $\mathbb{P}\left(Y_i=1 \mid \boldsymbol{X}_i^*\right)$ as:
\[
\begin{aligned}
	\mathbb{P}&\left(Y_i=1 \mid \boldsymbol{X}_i^*\right) \\&=\sum_{k=0}^1 \mathbb{P}\left(Y_i=1 \mid Y_i^*=k, \boldsymbol{X}_i^*\right) \mathbb{P}\left(Y_i^*=k \mid \boldsymbol{X}_i^*\right) \\
	&=\sum_{k=0}^1 \mathbb{P}\left(Y_i=1 \mid Y_i^*=k\right) \mathbb{P}\left(Y_i^*=k \mid \boldsymbol{X}_i^*\right) \\
	& =p_{01} \cdot(1-G(\boldsymbol{\beta}^{\top} \boldsymbol{X}_i^*))+p_{11} \cdot G(\boldsymbol{\beta}^{\top}\boldsymbol{X}_i^*) \\
	&=p_{01}+\left(p_{11}-p_{01}\right) G(\boldsymbol{\beta}^{\top} \boldsymbol{X}_i^*).
\end{aligned}
\]
Therefore we have
$p_i(\boldsymbol{\beta}) := \mathbb{P}(Y_i=1 \mid \boldsymbol{X}_i) = p_{01} + (p_{11} - p_{01})  \mathbb{E} [ G(\boldsymbol{\beta}^{\top} \boldsymbol{X}^*_i) \mid \boldsymbol{X}_i ]$. The log-likelihood function $\ell_n(\boldsymbol{\beta})$ in (\ref{log_likelihood}) can be rewritten as
\begin{align}
\label{log_likelihood1}
&\ell_n(\boldsymbol{\beta}) = \frac{1}{n} \sum_{i=1}^n \{ Y_i \log ( p_{01} + (p_{11} - p_{01}) \mathbb{E} [ G(\boldsymbol{\beta}^{\top} \boldsymbol{X}^*_i) \mid \boldsymbol{X}_i ] ) \nonumber \\
& + (1-Y_i) \log (1-p_{01} - (p_{11} - p_{01})\mathbb{E} [ G(\boldsymbol{\beta}^{\top} \boldsymbol{X}^*_i) \mid \boldsymbol{X}_i ] ) \}. 
\end{align}

To obtain the maximum likelihood estimate \(\widehat{\boldsymbol{\beta}}\), we maximize the log likelihood \(\ell_n(\boldsymbol{\beta})\) by solving the corresponding score equation. This optimization is typically carried out using iterative algorithms that require both the first and second derivatives of the log-likelihood. 
Specifically, we define the score vector and the conditional empirical Fisher information matrix as
\[
\mathbf{s}_n(\boldsymbol{\beta})
=
\frac{\partial \ell_n(\boldsymbol{\beta})}{\partial\boldsymbol{\beta}},
\quad
\mathbf{I}_n(\boldsymbol{\beta})
=
\frac{1}{n}\sum_{i=1}^n
\mathbb{E}
\left[
-\frac{\partial^2 \ell_i(\boldsymbol{\beta})}
{\partial\boldsymbol{\beta}\partial\boldsymbol{\beta}^{\top}}
\mid \boldsymbol{X}_i
\right].
\]
The following expression can be obtained through calculation
\begin{align}  
\label{score_general}
\mathbf{s}_n(\boldsymbol{\beta}) = &\frac{1}{n} \sum_{i=1}^n \frac{(p_{11}-p_{01})(Y_i - p_i(\boldsymbol{\beta}))}{p_i(\boldsymbol{\beta})(1-p_i(\boldsymbol{\beta}))} \mathbb{E}[ G'(\boldsymbol{\beta}^{\top} \boldsymbol{X}_i^*) \boldsymbol{X}_i^* \mid \boldsymbol{X}_i ], \\ 
\label{fisher_general}
\mathbf{I}_n(\boldsymbol{\beta}) = & \frac{1}{n} \sum_{i=1}^n \frac{(p_{11}-p_{01})^2}{p_i(\boldsymbol{\beta})(1-p_i(\boldsymbol{\beta}))} \mathbb{E}[ G'(\boldsymbol{\beta}^{\top} \boldsymbol{X}_i^*) \boldsymbol{X}_i^* \mid \boldsymbol{X}_i ] \\
&\cdot \mathbb{E}[ G'(\boldsymbol{\beta}^{\top} \boldsymbol{X}_i^*) \boldsymbol{X}_i^* \mid \boldsymbol{X}_i ]^{\top}. \nonumber
\end{align}

The maximum likelihood estimator $\widehat{\boldsymbol{\beta}}$ satisfies the first order condition  
$
\mathbf{s}_n(\widehat{\boldsymbol{\beta}}) = \mathbf{0}
$. In practice, we iteratively update the estimate via  
$
\boldsymbol{\beta}^{(t+1)} = \boldsymbol{\beta}^{(t)} + \big[ \mathbf{I}_n(\boldsymbol{\beta}^{(t)}) \big]^{-1} \mathbf{s}_n(\boldsymbol{\beta}^{(t)})$,  $t=0, 1, 2, \dots,
$
until convergence. 
Under regularity conditions, the consistency and asymptotic normality of $\widehat{\boldsymbol{\beta}}$ follow from standard maximum likelihood theory.

\subsection{Tractable Expressions for the Log Likelihood } \label{sec2.2}

The previous section establishes a general estimation framework. Based on the log-likelihood function given in  (\ref{log_likelihood1}), the key computational challenge reduces to evaluate the conditional expectation
$\mathbb{E}[ G(\boldsymbol{\beta}^{\top} \boldsymbol{X}_i^*) \mid \boldsymbol{X}_i ]$ and $\mathbb{E}[ G'(\boldsymbol{\beta}^{\top} \boldsymbol{X}_i^*) \boldsymbol{X}_i^* \mid \boldsymbol{X}_i ]$.
Closed-form expressions are generally unavailable without specifying both the joint distribution of
$(\boldsymbol{X}_i^*,\boldsymbol{X}_i)$ and the link function $G(\cdot)$.
For tractability, we assume additionally that the true covariates and measurement error follow a multivariate normal distribution $\boldsymbol{X}^*_i \sim N(\boldsymbol{\mu_{x^*}}, \boldsymbol{\Sigma_{x^*}})$, $\boldsymbol{U}_i \sim N(\mathbf{0}, \boldsymbol{\Sigma_u})$.
Under this assumption, the conditional distribution of $\boldsymbol{X}^*_i$ given $\boldsymbol{X}_i$ follows a multivariate normal, where the conditional mean and covariance are given explicitly by
$
\boldsymbol{\mu}^{(i)}_{\boldsymbol{x}^*\mid\boldsymbol{x}} = \boldsymbol{\Sigma_{x^* \mid x}} \bigl( \boldsymbol\Sigma_{\boldsymbol{x}^*}^{-1} \boldsymbol{\mu_{x^*}} + \boldsymbol{\Sigma}^{-1}_{\boldsymbol{u}} \boldsymbol{X}_i \bigr)
$
and
$
\boldsymbol{\Sigma_{x^* \mid x}} = (\boldsymbol{\Sigma}^{-1}_{\boldsymbol{x}^*} + \boldsymbol{\Sigma}^{-1}_{\boldsymbol{u}})^{-1}$.
Therefore, the conditional expectation term can be rewritten as
\begin{equation} \label{integral_G}
	\mathbb{E}[ G(\boldsymbol{\beta}^{\top} \boldsymbol{X}_i^*) \mid \boldsymbol{X}_i ] = \int G(\boldsymbol{\beta}^{\top} \boldsymbol{x}^*) \phi(\boldsymbol{x}^*; \boldsymbol{\mu}^{(i)}_{\boldsymbol{x}^*\mid\boldsymbol{x}}, \boldsymbol{\Sigma_{x^*|x}}) \, \mathrm{d}\boldsymbol{x}^*,
\end{equation}
where $\phi(\boldsymbol{x}^*; \boldsymbol{\mu}^{(i)}_{\boldsymbol{x}^*\mid\boldsymbol{x}}, \boldsymbol{\Sigma_{x^*|x}})$ denotes the multivariate normal density function with mean $\boldsymbol{\mu}^{(i)}_{\boldsymbol{x}^*\mid\boldsymbol{x}}$ and covariance matrix $\boldsymbol{\Sigma_{x^*|x}}$.

To further simplify the above integral, we derive its explicit expression under the probit link function, i.e., when $G(\cdot) = \Phi(\cdot)$. Note that, conditional on $\boldsymbol{X}_i$, the linear predictor $\boldsymbol{\beta}^{\top} \boldsymbol{X}^*_i$ follows a univariate normal distribution with mean $\boldsymbol{\beta}^{\top} \boldsymbol{\mu}^{(i)}_{\boldsymbol{x}^*\mid\boldsymbol{x}}$ and variance $\boldsymbol{\beta}^{\top} \boldsymbol{\Sigma_{x^*|x} }\boldsymbol{\beta}$. Using the identity $\mathbb{E}(\Phi(\xi)) = \Phi(\mu/({1+\sigma^2})^{1/2})$ for $\xi \sim N(\mu, \sigma^2)$, we obtain 
$ 
	\mathbb{E}[ G(\boldsymbol{\beta}^{\top} \boldsymbol{X}_i^*) \mid \boldsymbol{X}_i ] = \Phi(u_i)
$ with $
u_i := u_i(\boldsymbol{\beta}) = {\boldsymbol{\beta}^{\top} \boldsymbol{\mu}^{(i)}_{\boldsymbol{x}^*\mid\boldsymbol{x}}}/{({1+\boldsymbol{\beta}^{\top} \boldsymbol{\Sigma_{x^* \mid x} } \boldsymbol{\beta}})^{1/2}}
$. Consequently, we obtain $p_i(\boldsymbol{\beta}) = p_{01} + \left( p_{11} - p_{01} \right) \Phi\left( u_i \right)
$. Under the normality assumption and the probit link, the score function $\mathbf{s}_n(\boldsymbol{\beta})$ and the empirical Fisher matrix  $\mathbf{I}_n(\boldsymbol{\beta}) $ in (\ref{score_general})  admit an explicit form, given by the following expressions
\begin{equation} \label{probit_inference_quantities}
	\begin{aligned}
		\mathbf{s}_n(\boldsymbol{\beta}) &= \frac{1}{n} \sum_{i=1}^n \frac{(p_{11}-p_{01})(Y_i - p_i(\boldsymbol{\beta}))}{p_i(\boldsymbol{\beta})(1-p_i(\boldsymbol{\beta}))} \phi(u_i) \frac{\partial u_i}{\partial \boldsymbol{\beta}}, \\
		\mathbf{I}_n(\boldsymbol{\beta}) &= \frac{1}{n} \sum_{i=1}^n \frac{(p_{11}-p_{01})^2}{p_i(\boldsymbol{\beta})(1-p_i(\boldsymbol{\beta}))} \left( \phi(u_i) \right)^2 \frac{\partial u_i}{\partial \boldsymbol{\beta}} \left( \frac{\partial u_i}{\partial \boldsymbol{\beta}} \right)^{\top},
	\end{aligned}
\end{equation}
where the derivative of 
$u_i$ with respect to $\boldsymbol{\beta}$ is derived as
\begin{equation} \nonumber
	\frac{\partial u_{i}}{\partial \boldsymbol{\beta}} = \frac{\boldsymbol{\mu}^{(i)}_{\boldsymbol{x}^*\mid\boldsymbol{x}} (1 + \boldsymbol{\beta}^{\top} \boldsymbol{\Sigma_{x^{*}|x}} \boldsymbol{\beta}) - (\boldsymbol{\beta}^{\top} \boldsymbol{\mu}^{(i)}_{\boldsymbol{x}^*\mid\boldsymbol{x}}) \boldsymbol{\Sigma_{x^{*}|x}} \boldsymbol{\beta}}{(1 + \boldsymbol{\beta}^{\top} \boldsymbol{\Sigma_{x^{*}|x}} \boldsymbol{\beta})^{3/2}}.
\end{equation}

\subsection{Approximate Expressions for the Intractable Log Likelihood} \label{sec2.3}
Section~\ref{sec2.2} gives closed-form expressions under joint normality and the probit link. However, even when $\left(\boldsymbol{X}_i^*, \boldsymbol{X}_i\right)$ is jointly normal, tractable log likelihood expressions remain difficult to derive for a general link function $G(\cdot)$. To address this, this section presents an approximation method based on Gauss–Hermite quadrature. For a $K$-point Gauss-Hermite rule with nodes $x_k$ and weights $A_k$ \citep{stoer1980introduction},
\[
\int_{-\infty}^{\infty} f(t)e^{-t^2}dt
\approx
\sum_{k=1}^K A_k f(x_k).
\]

For a general smooth link function $G(\cdot)$, given the observed covariate $\boldsymbol{X}_i$, the linear term $\eta_i :=\eta_i(\boldsymbol{\beta})=\boldsymbol{\beta}^{\top} \boldsymbol{X}^*_i$ follows a univariate normal distribution with mean $\boldsymbol{\beta}^{\top} \boldsymbol{\mu}^{(i)}_{\boldsymbol{x}^*\mid\boldsymbol{x}}$ and variance $\boldsymbol{\beta}^{\top} \boldsymbol{\Sigma}_{\boldsymbol{x^*|x}}\boldsymbol{\beta}$. By the definition of expectation, the conditional expectation is equivalent to integrating over the distribution of $\eta_i$, yielding
\begin{equation} \label{expectation1}
    \mathbb{E}\left[ G(\eta_i) \mid \boldsymbol{X}_i \right] = \int G(\eta) \phi(\eta; \boldsymbol{\beta}^{\top}\boldsymbol{\mu}^{(i)}_{\boldsymbol{x}^*\mid\boldsymbol{x}}, \boldsymbol{\beta}^{\top} \boldsymbol{\Sigma}_{\boldsymbol{x^*|x}}\boldsymbol{\beta}) \, \mathrm{d}\eta.
\end{equation}
This integral is taken over the real line with a Gaussian weight, and can be approximated by Gauss-Hermite quadrature.

For $\mathbb{E}\left[ G'(\eta_i) \boldsymbol{X}_i^* \mid \boldsymbol{X}_i \right]$, we can decompose it using the law of iterated expectations:
$\mathbb{E}\left[ G'(\eta_i) \boldsymbol{X}_i^* \mid \boldsymbol{X}_i \right]
= \mathbb{E}\left[ \left. \mathbb{E}\left[ G'(\eta_i) \boldsymbol{X}_i^* \mid \eta_i, \boldsymbol{X}_i \right] \right| \boldsymbol{X}_i \right]$,
where $\mathbb{E}\left[ G'(\eta_i) \boldsymbol{X}_i^* \mid \eta_i, \boldsymbol{X}_i \right]
= G'(\eta_i) \cdot \mathbb{E}\left[ \boldsymbol{X}_i^* \mid \eta_i, \boldsymbol{X}_i \right]$. Note that the conditional distribution of $\boldsymbol{X}_i^*$ and $\eta_i = \boldsymbol{\beta}^\top \boldsymbol{X}_i^*$ given $\boldsymbol{X}_i$ follows a multivariate normal distribution. Using the conditional expectation formula for multivariate normal distributions, we obtain $\mathbb{E}\left[ \boldsymbol{X}_i^* \mid \eta_i = \eta, \boldsymbol{X}_i \right]= \boldsymbol{\mu}^{(i)}_{\boldsymbol{x}^*\mid\boldsymbol{x}} + (\boldsymbol{\Sigma}_{\boldsymbol{x^*|x}} \boldsymbol{\beta})(\eta - \boldsymbol{\beta}^{\top} \boldsymbol{\mu}^{(i)}_{\boldsymbol{x}^*\mid\boldsymbol{x}})/(\boldsymbol{\beta}^{\top} \boldsymbol{\Sigma}_{\boldsymbol{x^*|x}}\boldsymbol{\beta})$,
which further yields:
\begin{align} \label{expectation3}
    &\mathbb{E}\left[ G'(\eta_i) \boldsymbol{X}_i^* \mid \boldsymbol{X}_i \right] = \boldsymbol{\mu}^{(i)}_{\boldsymbol{x}^*\mid\boldsymbol{x}}\mathbb{E}\left[ G'(\eta_i) \mid \boldsymbol{X}_i \right] \nonumber \\ 
    &+ \frac{\boldsymbol{\Sigma}_{\boldsymbol{x^*|x}} \boldsymbol{\beta}}{\boldsymbol{\beta}^{\top} \boldsymbol{\Sigma}_{\boldsymbol{x^*|x}}\boldsymbol{\beta}}\mathbb{E}\left[ G'(\eta_i) (\eta_i - \boldsymbol{\beta}^{\top} \boldsymbol{\mu}^{(i)}_{\boldsymbol{x}^*\mid\boldsymbol{x}}) \mid \boldsymbol{X}_i \right]
\end{align}
Performing the change of variable $t=(\eta - \boldsymbol{\beta}^{\top} \boldsymbol{\mu}^{(i)}_{\boldsymbol{x}^*\mid\boldsymbol{x}})/(\sqrt{2 \boldsymbol{\beta}^{\top} \boldsymbol{\Sigma}_{\boldsymbol{x^*|x}}\boldsymbol{\beta}})$ and substituting into (\ref{expectation1}) and (\ref{expectation3}) respectively, we can eventually derive the approximation:
\begin{equation} \label{final_expression1}
 \mathbb{E}\left[ G(\eta_i) \mid \boldsymbol{X}_i \right] \approx \frac{1}{\sqrt{\pi}} \sum_{k=1}^K A_k \cdot G( \boldsymbol{\beta}^{\top} \boldsymbol{\mu}^{(i)}_{\boldsymbol{x}^*\mid\boldsymbol{x}} + x_k \sqrt{2 \boldsymbol{\beta}^{\top} \boldsymbol{\Sigma}_{\boldsymbol{x^*|x}}\boldsymbol{\beta}} )
\end{equation}
\begin{equation} \label{final_expression2}
    \begin{aligned} 
    \mathbb{E}&\left[ G'(\eta_i) \boldsymbol{X}_i^* \mid \boldsymbol{X}_i \right] \\
    & \approx \frac{1}{\sqrt{\pi}} \sum_{k=1}^K A_k G'(\boldsymbol{\beta}^{\top} \boldsymbol{\mu}^{(i)}_{\boldsymbol{x}^*\mid\boldsymbol{x}} + x_k \sqrt{2 \boldsymbol{\beta}^{\top} \boldsymbol{\Sigma}_{\boldsymbol{x^*|x}}\boldsymbol{\beta}}) \\
    &\cdot \left[\boldsymbol{\mu}^{(i)}_{\boldsymbol{x}^*\mid\boldsymbol{x}}  + x_k \frac{\sqrt{2}\boldsymbol{\Sigma}_{\boldsymbol{x^*|x}} \boldsymbol{\beta}}{\sqrt{\boldsymbol{\beta}^{\top} \boldsymbol{\Sigma}_{\boldsymbol{x^*|x}}\boldsymbol{\beta}}}\right]
    \end{aligned}
\end{equation}

Substituting (\ref{final_expression1}) into (\ref{log_likelihood1}) and (\ref{final_expression2}) into (\ref{score_general}) and (\ref{fisher_general}) yields the log-likelihood function, score function, and Fisher information matrix for the general link function $G(\cdot)$, respectively.

\subsection{Estimation of Measurement Error Covariance}
\label{Estimation of Measurement Error Covariance}
Note that the quantities $
\boldsymbol{\mu}^{(i)}_{\boldsymbol{x}^*\mid\boldsymbol{x}} = \boldsymbol{\Sigma_{x^* \mid x}} \bigl( \boldsymbol\Sigma_{\boldsymbol x^*}^{-1} \boldsymbol{\mu_{x^*}} + \boldsymbol{\Sigma}^{-1}_{\boldsymbol{u}} \boldsymbol{X}_i \bigr)
$
and
$
\boldsymbol{\Sigma_{x^* \mid x}} = (\boldsymbol{\Sigma}^{-1}_{\boldsymbol{x^*}} + \boldsymbol{\Sigma}^{-1}_{\boldsymbol{u}})^{-1}$ are unknown,  we need to estimate $\boldsymbol{\mu_{x^*}}$, $\boldsymbol{\Sigma_{x^*}}$, and $\boldsymbol{\Sigma_{u}}$  respectively.  Recall that 
$\boldsymbol{X}=\boldsymbol{X}^*+\boldsymbol{U}$, where  
$\boldsymbol{X}^* \sim N(\boldsymbol{\mu_{x^*}}, \boldsymbol{\Sigma_{x^*}})$ and  are independent of the measurement error $\boldsymbol{U} \sim N(\mathbf{0}, \boldsymbol{\Sigma_u})$.  Denote the mean and covariance of $\boldsymbol{X}$ by
$\boldsymbol{\mu_{x}}$ and $\boldsymbol{\Sigma_{x}}$ respectively. It follows that $\boldsymbol{\mu_{x}}=\boldsymbol{\mu_{x^*}} $, $\boldsymbol{\Sigma_{x}}=\boldsymbol{\Sigma_{x^*}}+\boldsymbol{\Sigma_{u}}$. Therefore, we can estimate $\boldsymbol{\mu_{x^*}}$ and $\boldsymbol{\Sigma_x}$ using the sample mean $\widehat{\boldsymbol{\mu}}_{\boldsymbol{x}}$ and sample covariance matrix $\widehat{\boldsymbol{\Sigma}}_{\boldsymbol{x}}$ computed from the observed data $\{\boldsymbol{X}_i\}_{i=1}^n$. 
Let $\widehat{\boldsymbol{\Sigma}}_{\boldsymbol{u}}$ denote an estimator of $\boldsymbol{\Sigma_u}$ to be specified later. Then the covariance matrix of the true covariates can be estimated as  
$
\widehat{\boldsymbol{\Sigma}}_{\boldsymbol{x^*}} = \widehat{\boldsymbol{\Sigma}}_{\boldsymbol{x}} - \widehat{\boldsymbol{\Sigma}}_{\boldsymbol{u}},
$
with a positive-semidefinite adjustment when necessary.

We follow \citet{Luo03072025, luo2025penalization} and employ a bootstrap procedure to approximate $\boldsymbol{\Sigma_u}$ by a diagonal matrix without repeated measurements.
Let $\boldsymbol{X} = (X_1, \dots, X_d)$ denote a $d$-dimensional variable, and let $\boldsymbol{X}_{-j}$ for $j = 1, 2, \dots, d$ represent the vector excluding the $j$th variable $X_j$. We perform principal component regression (PCR) between $X_i$ and $\boldsymbol{X}_{-i}$, and estimate the variance of the regression residual, denoted by $\hat \sigma_i^2$, as the average of the residual sum of squares. An estimator for $\boldsymbol{\Sigma_u}$ is the diagonal matrix 
$\widehat {\boldsymbol{\Sigma}}_{\boldsymbol{u},0}=\operatorname{diag} (\hat{\sigma}_1^2, \hat{\sigma}_2^2, \dots, \hat {\sigma}_d^2)$.  
To improve estimation stability, a bootstrap approach is employed. Given a prespecified number of replications $m$ and a bootstrap sample size $n_b$, we repeatedly draw random samples of size $n_b$ with replacement from $\mathcal{D}_n = \{(\boldsymbol{X}_i, Y_i)\}_{i=1}^n$ and apply the same PCR procedure to each bootstrap sample. Denoting the $m$ estimates as $\widehat{\boldsymbol{\Sigma}}_{\boldsymbol{u},i}$ for $i=1,\dots,m$, the final estimator is $\widehat{\boldsymbol{\Sigma}}_{\boldsymbol{u}} = m^{-1}\sum_{i=1}^m \widehat{\boldsymbol{\Sigma}}_{\boldsymbol{u},i}$.

In the bootstrap procedure, we approximate the full measurement error covariance matrix $\boldsymbol{\Sigma_u}$ by a diagonal matrix consisting of its estimated diagonal elements. 
This diagonal approximation is appropriate when measurement errors across covariates are independent or weakly correlated and in practice the measurement errors associated with different covariates are generally mutually independent. It's also justified by empirical evidence from \citet{Luo03072025, luo2025penalization}.
Furthermore, the bootstrap results are sensitive to two key parameters: the bootstrap sample size $n_b$ and the number of resamples $m$. In our framework, the bootstrap sample size $n_b$ is chosen to be only slightly larger than the dimension $d$ to meet the low rank requirement, which facilitates better estimation. The value of $m$ is selected to balance computational cost and estimation accuracy.

\section{Model Inference and Asymptotic Properties}
\subsection{R\'{e}nyi DP and Feasibility Region}
As specified in (\ref{P_matrix}), we consider label differential privacy, where only the response variable is subject to privacy protection. Two datasets $D,D'\in\mathcal{D}$ are adjacent if they differ in one response value while all covariates remain unchanged. We adopt R\'{e}nyi differential privacy \citep{mironov2017renyi} to account for privacy loss. By expressing the privacy guarantee through R\'{e}nyi divergence, $(\alpha, \varepsilon)$-R\'{e}nyi DP provides a convenient composition rule that can yield tighter accounting for iterative mechanisms than a direct analysis under \((\varepsilon,\delta)\)-DP \citep{mironov2017renyi,zhu2019poission,feldman2021individual}. In our setting, the $(\alpha, \varepsilon)$-R\'{e}nyi DP constraints also
provide an explicit characterization of the feasible randomized
response mechanisms, enabling the subsequent optimization. We give its formal definition below.
\begin{definition}[$(\alpha,\varepsilon)$-R\'{e}nyi DP]
\label{RDP}
A randomized mechanism $\mathcal{M}: \mathcal{D} \to \mathcal{R}$ satisfies $(\alpha, \varepsilon)$-R\'{e}nyi DP if for any two adjacent datasets $D, D' \in \mathcal{D}$, the R\'{e}nyi divergence of order $\alpha > 1$ between the distributions of $\mathcal{M}(D)$ and $\mathcal{M}(D')$ is bounded by $\varepsilon$. That is,
\begin{align*}
&D_\alpha\left(\mathcal{M}(D) \parallel \mathcal{M}(D')\right) =: \\
&\frac{1}{\alpha - 1} \log \mathbb{E}_{y \sim \mathcal{M}(D')} \left \{ \left( \frac{\mathbb{P}(\mathcal{M}(D) = y)}{\mathbb{P}(\mathcal{M}(D') = y)} \right)^\alpha \right \}\leq \varepsilon.
\end{align*}
\end{definition}
In this definition, the parameter $\varepsilon$ quantifies the upper bound on the R\'{e}nyi divergence, representing the level of privacy protection. For a fixed bound, larger $\alpha$ controls higher moments of the privacy loss and approaches the $(\varepsilon, 0)$-DP regime as $\alpha\to\infty$.
Any mechanism satisfying $(\alpha, \varepsilon)$-R\'{e}nyi DP can be converted to one satisfying $(\varepsilon', \delta)$-DP for any $\delta > 0$ via well established conversion formulas \cite{mironov2017renyi}.
We then characterize the feasible regions for the randomized response parameters $(p_{00}, p_{11})$ under the $(\alpha,\varepsilon)$-R\'{e}nyi DP constraints. 

\begin{lemma}
    [Feasibility Region]
    \label{def:feasibility} A randomized response mechanism satisfies $(\alpha,\varepsilon)$-R\'{e}nyi differential privacy when its parameter pair $(p_{00}, p_{11})$  lies in $\mathcal{R}_{\mathrm{RDP}}$, defined as the intersection of the unit square $[0,1]^2$ and a convex set described by the level sets of the R\'{e}nyi divergence. Specifically, the parameters in $\mathcal{R}_{\mathrm{RDP}}$ must satisfy $p_{00} + p_{11} > 1$ along with the following two inequalities$$
\begin{cases}
 p_{00}^{\alpha} (1-p_{11})^{1-\alpha} + (1-p_{00})^{\alpha} p_{11}^{1-\alpha} \le \exp((\alpha-1)\varepsilon), \\
 (1-p_{11})^{\alpha} p_{00}^{1-\alpha} + p_{11}^{\alpha} (1-p_{00})^{1-\alpha} \le \exp((\alpha-1)\varepsilon).
\end{cases}
$$
\end{lemma}

\begin{figure}[htbp]
    \centering
    \includegraphics[width=0.9\linewidth]{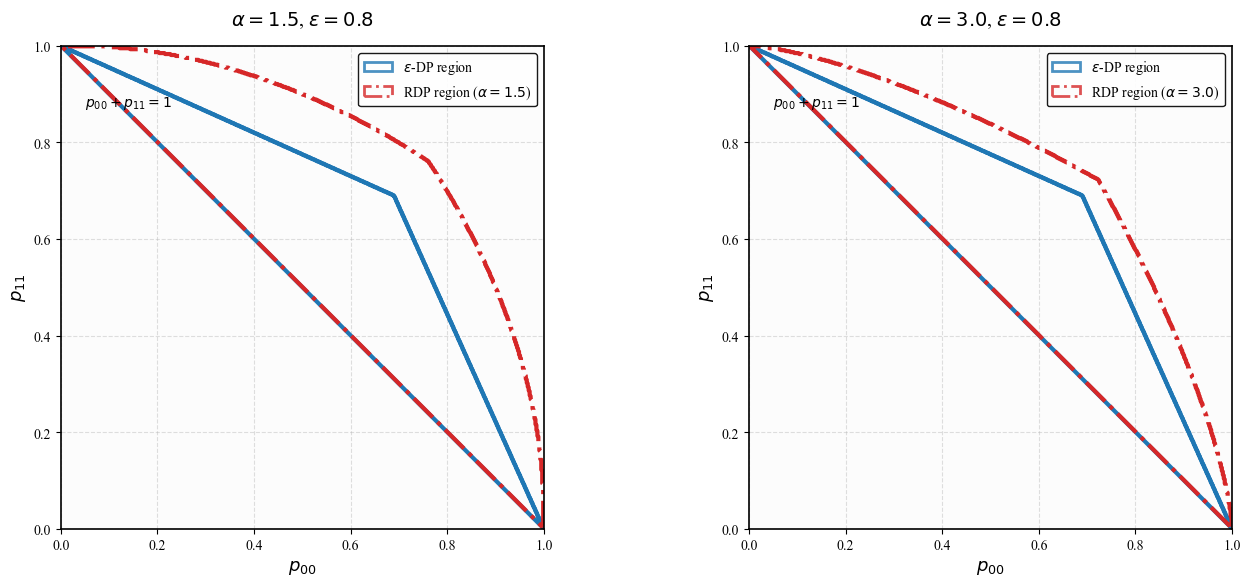}
    \caption{Schematic diagrams of the feasible regions: 
    The nonlinear $(\alpha, \varepsilon)$-R\'{e}nyi DP region contains the linear $(\varepsilon, 0)$-DP feasible region for the displayed parameters.
    The two subfigures correspond to two distinct values of $\alpha=1.5, 3$, respectively. }
    \label{feasible region}
\end{figure}

The constraints specified in Lemma \ref{def:feasibility} can be derived from Definition \ref{RDP}, and we impose $p_{00} + p_{11} > 1$ as we mentioned in Section \ref{sec:binary RR models}.
To provide an intuitive understanding of the feasibility region, we select $\alpha=\{1.5,3\}$ and $\varepsilon=0.8$ and construct the corresponding feasible regions for $(\alpha, \varepsilon)$-R\'{e}nyi differential privacy. These regions are visualized together with the $(\varepsilon, 0)$-DP region for contrast in Figure \ref{feasible region}. The diagrams illustrate that $(\alpha, \varepsilon)$-R\'{e}nyi differential privacy relaxes the $(\varepsilon, 0)$-DP condition, and that this relaxation weakens as $\alpha$ grows, causing the R\'{e}nyi DP region to approach the  $(\varepsilon, 0)$-DP case more closely.

\subsection{Optimal Mechanism}
\label{sec:optimal mechanism}
We now derive the optimal mechanisms for the randomized response binary model with measurement error.  
Following \citet{zhang2025differentially}, we adopt the T-optimality criterion from optimal experimental design \citep{pukelsheim2006optimal,yue2019t}, which maximizes the trace of the Fisher information matrix:
\begin{align*}
    & \mathbf{T}(\boldsymbol{\beta}; p_{00}, p_{11}) =\mathrm{tr} ( \mathbf{I}_n(\boldsymbol{\beta}; p_{00}, p_{11}) ) = \frac{1}{n} \sum_{i=1}^n \frac{\left(p_{00}+p_{11}-1\right)^2}{p_i(\boldsymbol{\beta})\left(1-p_i(\boldsymbol{\beta})\right)} \\
    & \cdot\mathbb{E}( G'(\boldsymbol{\beta}^{\top} \boldsymbol{X}_i^*)\boldsymbol{X}_i^* \mid \boldsymbol{X}_i )^{\top} \mathbb{E}(G'(\boldsymbol{\beta}^{\top} \boldsymbol{X}_i^*)\boldsymbol{X}_i^* \mid \boldsymbol{X}_i ).
\end{align*}
Specifically, we optimize over the randomized response  parameters $(p_{00}, p_{11})$ under the $(\alpha, \varepsilon)$-R\'{e}nyi DP constraints, which confine the parameters to the feasible region $R_{\text{RDP}}$. The optimal parameters are therefore obtained by solving
$$
(p_{00}^*,p_{11}^*)=\underset{(p_{00},p_{11})\in\mathcal{R_{RDP}}}{\operatorname*{\operatorname*{\arg\max}}}\mathbf{T}\left(\boldsymbol{\beta};p_{00},p_{11}\right).
$$

Note that in the optimization expression, the term containing the expectations is independent of the randomized response parameters $(p_{00},p_{11})$. Thus, the problem effectively reduces to optimizing the leading term. This simplification facilitates differentiation and enables the pursuit of an analytical optimum. To this end, we present the supporting lemma below.

\begin{lemma}[Coordinatewise monotonicity]
\label{boundary}
On $0<p_{01}<p_{11}<1$, if $0<\sum_{i=1}^n\|\mathbb E\{G'(\boldsymbol\beta^\top\boldsymbol X_i^*)\boldsymbol X_i^*\mid\boldsymbol X_i\}\|^2<\infty$, then $\mathbf T(\boldsymbol\beta;p_{00},p_{11})$ is strictly increasing in each reporting probability. Hence it has no local maximizer in the interior of $\mathcal R_{\rm RDP}$.
\end{lemma}

The proof of Lemma~\ref{boundary} is in the Supplementary Material.
For the binary randomized response  mechanism, the $(\alpha, \varepsilon)$-R\'{e}nyi DP constraint is symmetric in $p_{00}$ and $p_{11}$, which leads to the feasible region $\mathcal{R}_{RDP}$ being symmetric with respect to the line $p_{00} = p_{11}$. In pursuit of fairness in privacy and a concise closed-form solution, we further impose $p_{00}=p_{11}$, implying that both binary responses share an equal probability of being flipped. We therefore focus on the symmetric feasible class
\[
\mathcal R_{\rm sym}=\{p\in(1/2,1):(p,p)\in\mathcal R_{\rm RDP}\}.
\]
and establish the following Theorem \ref{optimal RR params}.

\begin{theorem}[Optimal symmetric randomized response]
\label{optimal RR params}
Let $\alpha>1$, $\varepsilon>0$, and suppose the nondegeneracy condition of Lemma~\ref{boundary} holds. The unique maximizer of
$\mathbf T(\boldsymbol{\beta};p,p)$ over
$p\in\mathcal R_{\rm sym}$ is
$
p^*=k^*/(1+k^*),
$
where $k^*>1$ is the unique solution of
\begin{equation}\label{eq:characteristic}
k^\alpha+k^{1-\alpha}
-(1+k)\exp\{(\alpha-1)\varepsilon\}=0.
\end{equation}
\end{theorem}

Within the symmetric class, $p^*$ depends only on $(\alpha,\varepsilon)$.
This property separates the choice of perturbation parameters from the data distribution, thereby avoiding changes in the optimal perturbation scheme due to data-specific features and simplifying the derivation of the optimality conditions.

\subsection{Large-Sample Inference}

Our objective is to estimate the true regression parameter $\boldsymbol\beta_*$ by maximizing the average log-likelihood
$\ell_n(\boldsymbol\beta)$ in (\ref{log_likelihood}). Although this dependence is suppressed in the notation, the likelihood depends not only on $\boldsymbol\beta$, but also on the parameters governing the measurement error model. We collect these nuisance parameters as
\[
\boldsymbol\zeta
=
\left(
\boldsymbol\mu_{x^*},
\operatorname{vech}(\boldsymbol\Sigma_{x^*}),
\operatorname{vech}(\boldsymbol\Sigma_u)
\right),
\]
where $\operatorname{vech}(\cdot)$ stacks the lower triangular entries of a symmetric matrix.
Although $\boldsymbol\zeta$ is not of direct interest, it is required to characterize the conditional distribution of
$\boldsymbol X_i^*$ given the observed covariate $\boldsymbol X_i$. 
We consider an oracle setting, where $\boldsymbol\zeta_0$ is known, and a plug-in setting, where it is replaced by $\widehat{\boldsymbol\zeta}$. The plug-in theory applies only when
$\boldsymbol\zeta_0$ is identifiable under the available data or
auxiliary-information regime and $\widehat{\boldsymbol\zeta}$ satisfies the asymptotic linear representation required by Condition A5 in the Supplementary Material.

\begin{theorem}[Oracle and plug-in likelihood inference]
\label{thm:asymptotic_normality}
Let $Z_i=(\boldsymbol X_i,Y_i)$, $i=1,\ldots,n$, be i.i.d., and treat
$0<p_{01}<p_{11}<1$ as fixed design constants. Define
\[
\boldsymbol s_i(\boldsymbol\beta,\boldsymbol\zeta)
=
\frac{\partial
\ell_i(\boldsymbol\beta,\boldsymbol\zeta)}
{\partial\boldsymbol\beta}.
\]
Suppose Conditions A1--A6 in the Supplementary Material hold. Then
$\widehat{\boldsymbol\beta}\xrightarrow{p}\boldsymbol\beta_*.$
Let
\[
\boldsymbol H
=
-\mathbb E\left[
\left.
\frac{\partial\boldsymbol s_i(\boldsymbol\beta,\boldsymbol\zeta_0)}
{\partial\boldsymbol\beta^\top}
\right|_{\boldsymbol\beta
=\boldsymbol\beta_*}
\right], 
\boldsymbol J
=
\mathbb E\left[
\boldsymbol s_i(\boldsymbol\beta_*,\boldsymbol\zeta_0)
\boldsymbol s_i(\boldsymbol\beta_*,\boldsymbol\zeta_0)^\top
\right].
\]
In the oracle case,
\[
\sqrt n(\widehat{\boldsymbol\beta}-\boldsymbol\beta_*)
\xrightarrow{d}
N(\boldsymbol0,\boldsymbol V_{\rm or}),
\quad
\boldsymbol V_{\rm or}
=
\boldsymbol H^{-1}\boldsymbol J\boldsymbol H^{-\top}.
\]
In the plug-in case, let $\boldsymbol\psi_\zeta$ denote the mean-zero
influence function of $\widehat{\boldsymbol\zeta}$ in Condition A5. Let
\[
\boldsymbol B
=
\mathbb E\left[
\left.
\frac{\partial\boldsymbol s_i(\boldsymbol\beta_*,\boldsymbol\zeta)}
{\partial\boldsymbol\zeta^\top}
\right|_{\boldsymbol\zeta=\boldsymbol\zeta_0}
\right].
\]
Then
\[
\sqrt n(\widehat{\boldsymbol\beta}-\boldsymbol\beta_*)
\xrightarrow{d}
N(\boldsymbol0,\boldsymbol V_{\rm plug}),
\]
where
\[
\boldsymbol V_{\rm plug}
=
\boldsymbol H^{-1}
\operatorname{Var}\left\{
\boldsymbol s_i(\boldsymbol\beta_*,\boldsymbol\zeta_0)
+
\boldsymbol B\boldsymbol\psi_\zeta(Z_i)
\right\}
\boldsymbol H^{-\top}.
\]
When the exact conditional likelihood is correctly specified, so that
\[
Y_i\mid\boldsymbol X_i
\sim
\operatorname{Bernoulli}
\{p_i(\boldsymbol\beta_*,\boldsymbol\zeta_0)\},
\]
the information identity gives $\boldsymbol J=\boldsymbol H$, and hence
$\boldsymbol V_{\rm or}=\boldsymbol H^{-1}$. Moreover, the conditional
empirical Fisher information defined in (\ref{fisher_general}) satisfies
\[
\mathbf I_n(\widehat{\boldsymbol\beta})^{-1}
\xrightarrow{p}
\boldsymbol V_{\rm or}.
\]
\end{theorem}

The detailed regularity conditions and proof are given in the Supplementary Material. The asymptotic normality established in Theorem \ref{thm:asymptotic_normality} provides the foundation for constructing large sample confidence intervals.
\begin{corollary}\label{cor:CI}
Under Theorem~\ref{thm:asymptotic_normality}, let $\widehat{\boldsymbol V}$ be a consistent estimator of the relevant asymptotic covariance matrix, either $\boldsymbol V_{\rm or}$ or $\boldsymbol V_{\rm plug}$. Then an asymptotic $(1-\alpha_{\rm sig})$ confidence interval for $\beta_{*,j}$ is
\begin{equation} \label{CI_beta}
\left[
    \widehat\beta_j
    \pm
    z_{1-\alpha_{\rm sig}/2}
    \sqrt{\widehat V_{jj}/n}
\right].
\end{equation}
In the correctly specified exact oracle case, $\widehat{\boldsymbol V}$ may be taken as the inverse estimated Fisher information. In the plug-in case, $\widehat{\boldsymbol V}$ must also account for the uncertainty in estimating the nuisance parameters.
\end{corollary}
The plug-in inference result in Theorem \ref{thm:asymptotic_normality} requires identifiable
nuisance parameters and estimators satisfying Condition A5.
Without replicate measurements, the diagonal bootstrap PCR
procedure in Section \ref{Estimation of Measurement Error Covariance}
provides a working approximation to $\boldsymbol{\Sigma_u}$,
which is not generally identifiable from observed covariates alone. 
We report conditional Fisher intervals that treat the estimated nuisance parameters as fixed. Their empirical coverage therefore does not validate the full plug-in result.

\section{Numerical  Analysis }
In this section, we investigate the finite sample performance of our proposed model via simulation studies. We first report the results for the probit regression model. Results from other models like logistic regression and Cauchy distribution can be obtained through the approximate method as we mentioned in Section \ref{sec2.3}. We present the results for the logistic regression. The Cauchy distribution has similar results and is therefore omitted.

\subsection{Simulation Analysis} \label{sec41}
We set the dimension $d = 5$, the sample size $n = 4000$, and the parameter vector $\boldsymbol{\beta_*} = [3, -2, 1.5, -0.5, 2]^{\top}$. The true covariate $\boldsymbol{X}^* = (x_1^*, \ldots, x_d^*)^{\mathrm{T}}$ follows a multivariate normal distribution $N(0, \boldsymbol{\Sigma_{x^*}})$, where the covariance matrix $\boldsymbol{\Sigma_{x^*}}$ has an autoregressive structure with entries $(\boldsymbol{\Sigma_{x^*}})_{jl}=0.5^{|j-l|}, 1 \le j, l \le d $. Independent of $\boldsymbol{X}^*$, the measurement error $\boldsymbol{U} \sim N(0, \boldsymbol{\Sigma_u})$, where $\boldsymbol{\Sigma_u}$ is a diagonal matrix whose diagonal entries are independently and uniformly drawn from the interval $(0.2, 0.4)$. We apply the bootstrap PCR approach in Section \ref{Estimation of Measurement Error Covariance} to estimate $\boldsymbol{\Sigma_u}$ with the bootstrap sample size $n_b = 7$, and replicate $m = 500$ times. The resulting covariance estimate serves as a working approximation with favorable performance. The observed covariate $\boldsymbol{X} = \boldsymbol{X}^* + \boldsymbol{U}$. The true label $Y_i^* \sim \text{Bernoulli}( G(\boldsymbol{\beta}_*^{\top} \boldsymbol{X}^*_i))$.

To examine the effect of different privacy, we consider $(\alpha,\varepsilon)$-R\'{e}nyi DP with different combinations of $\alpha$ and $\varepsilon$. Among them, $\alpha \in \{1.5, 3, 5\}$. The privacy budget parameter $\varepsilon$ is varied across a deliberately broad and irregular set: $\{0.05, 0.07, 0.09, 0.1, 0.4, 0.5, 0.7, 1\}$. This range allows a comprehensive demonstration of the effectiveness of the method under varying privacy guarantees. With $\alpha$ and $\varepsilon$ specified, the optimal randomized response parameters $p_{00}$ and $p_{11}$ can be determined by equation in (\ref{eq:characteristic}). Correspondingly, we can obtain  the randomized response $Y_i$.
 
All simulation results are based on $B = 100$ independent replications. For the $b$-th replication, let $\widehat{\boldsymbol{\beta}}^{(b)}$ denote the parameter estimator. The corresponding coverage probability is computed as $\text{CP}_b =  \sum_{j=1}^d \mathbb{I}( \beta^{(b)}_{*,j} \in \mathrm{CI}_{1-\alpha_{sig}}^{b}(\beta_{*j}) )/d$, where $\mathrm{CI}_{1-\alpha_{sig}}^{b}(\beta_{*j})$ is the conditional Fisher intervals. Model performance is evaluated using the mean squared error, $\text{MSE}(\boldsymbol{\hat{\beta}}) = (Bd)^{-1} \sum_{b=1}^B \|\widehat{\boldsymbol{\beta}}^{(b)} - \boldsymbol{\beta}_*\|^2$, and the average coverage probability, $\text{ACP}(\boldsymbol{\hat{\beta}}) = B^{-1} \sum_{b=1}^B\text{CP}_b$, of the empirical $95\%$ confidence interval. We compare four approaches: the naive estimator, which ignores both covariate measurement error and response perturbation; the x-corrected method, which corrects only covariate error; the y-corrected method, which corrects only response perturbation; and the proposed joint x-y-corrected method. The corresponding estimators are denoted by
$\widehat{\boldsymbol{\beta}}_{\text{naive}}$, $\widehat{\boldsymbol{\beta}}_{\text{x-cor}}$, $\widehat{\boldsymbol{\beta}}_{\text{y-cor}}$, and $\widehat{\boldsymbol{\beta}}_{\text{pro}}$, respectively.
\begin{figure}[htbp]
    \centering
    \includegraphics[width=1\linewidth]{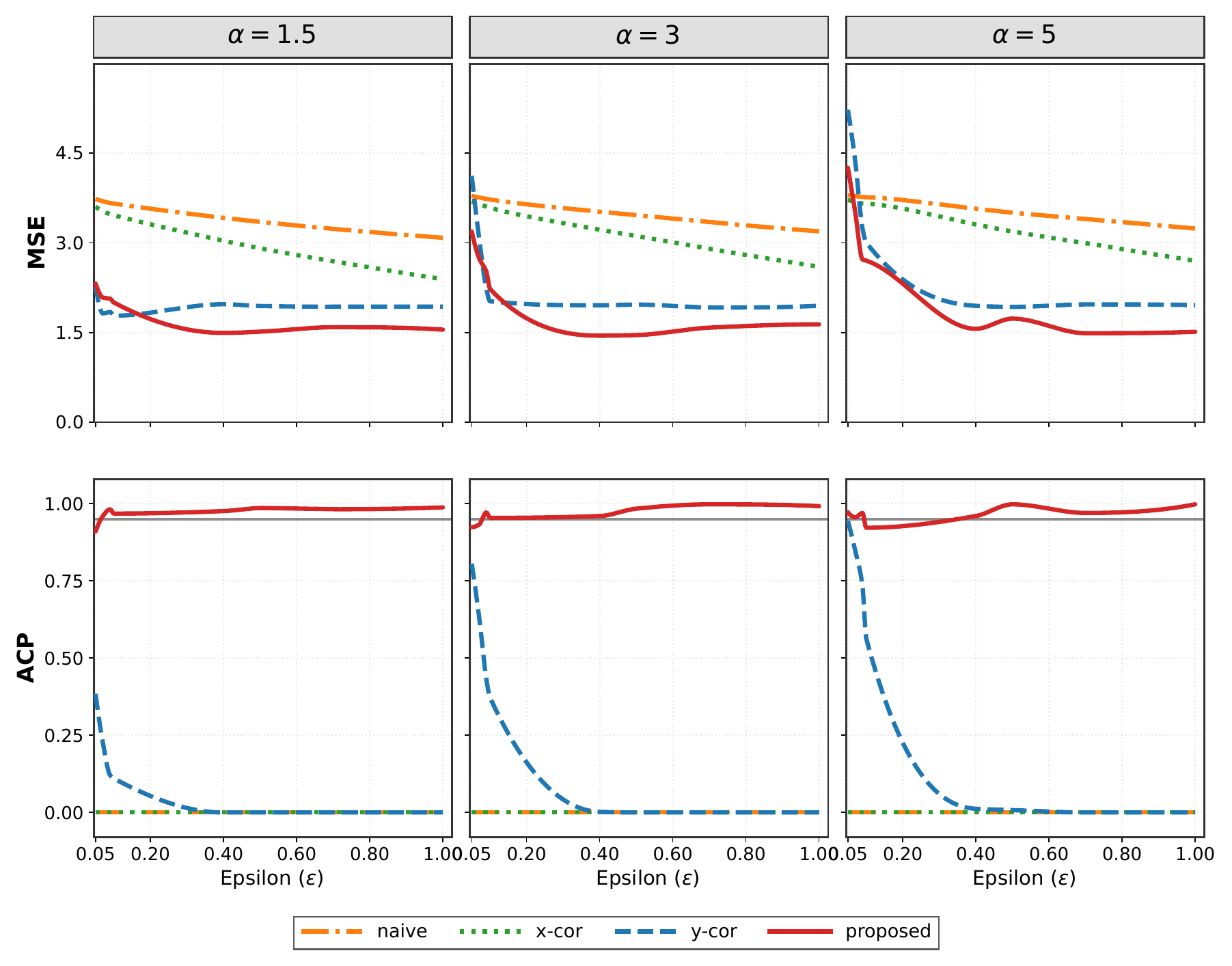}
    \caption{MSE and ACP of four estimation approaches for the probit model: the naive  estimator $\widehat{\boldsymbol{\beta}}_{\text{naive}}$ (dot-dash), the x-corrected only method $\widehat{\boldsymbol{\beta}}_{\text{x-cor}}$ (dotted), the y-corrected only method $\widehat{\boldsymbol{\beta}}_{\text{y-cor}}$ (dashed), and the proposed  method $\widehat{\boldsymbol{\beta}}_{\text{pro}}$ (solid).}
    \label{fig:simulation}
\end{figure}

Figure \ref{fig:simulation} presents the results under a probit data generating process.
As shown, $\widehat{\boldsymbol{\beta}}_{\text{naive}}$ and $\widehat{\boldsymbol{\beta}}_{\text{x-cor}}$ exhibit relatively large MSEs, whereas accounting for randomized responses substantially lowers coefficient MSEs. The proposed estimator $\widehat{\boldsymbol{\beta}}_{\text{pro}}$ achieves lower MSE than $\widehat{\boldsymbol{\beta}}_{\text{y-cor}}$ in most settings. 
When $\varepsilon$ is small, corresponding to stronger privacy constraints, label randomization dominates the estimation error, so the additional improvement from covariate correction is relatively modest and the MSE of $\widehat{\boldsymbol{\beta}}_{\text{pro}}$ is close to that of $\widehat{\boldsymbol{\beta}}_{\text{y-cor}}$. 
As $\varepsilon$ increases, the MSE of both estimators generally declines, and the advantage of joint correction becomes more apparent in many settings.
Overall, for a fixed $\varepsilon$, larger $\alpha$ imposes a stricter RDP constraint and is associated with greater estimation error.

The proposed method achieves empirical ACP near or above the nominal 95\% level, whereas the other three methods have substantially lower coverage. This suggests that its conditional Fisher intervals capture much of the variability arising from both sources of perturbation, although they can be conservative and relatively wide when privacy protection is strong.

\begin{figure}[htbp]
    \centering
    \includegraphics[width=1\linewidth]{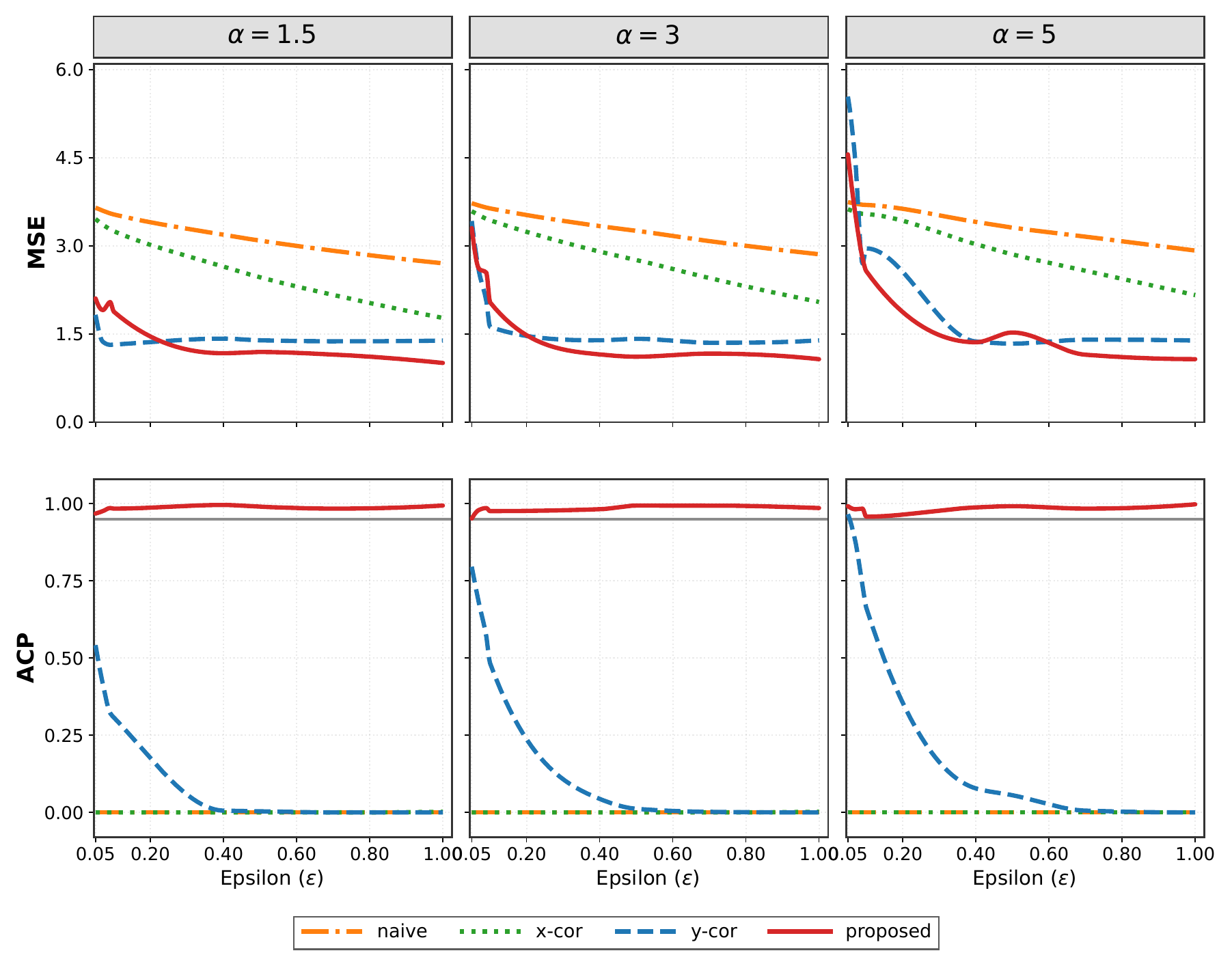}
    \caption{MSE and ACP of four estimation approaches for the logistic model: the naive  estimator $\widehat{\boldsymbol{\beta}}_{\text{naive}}$ (dot-dash), the x-corrected only method $\widehat{\boldsymbol{\beta}}_{\text{x-cor}}$ (dotted), the y-corrected only method $\widehat{\boldsymbol{\beta}}_{\text{y-cor}}$ (dashed), and the proposed  method $\widehat{\boldsymbol{\beta}}_{\text{pro}}$ (solid).}
    \label{fig:logistic_simulation}
\end{figure}
For logistic regression, the log-likelihood is evaluated using the Gauss-Hermite approximation in Section~\ref{sec2.3}.
Figure~\ref{fig:logistic_simulation} shows patterns similar to the probit case. The proposed method achieves competitive MSE and substantially higher ACP than the alternatives. When $\varepsilon$ is small, its MSE can be comparable to or slightly larger than that of the y-corrected method, likely because correcting covariate measurement error introduces additional variance.

We additionally compare our method with randomized-response-aware regression calibration (RR-aware RC), which replaces the conditional integration over latent covariates with an approximation based on their conditional mean. This benchmark yields lower coefficient MSE in several simulation settings with finite sample, illustrating the trade-off between full likelihood correction and estimation based on approximation. Complete comparisons and robustness experiments are provided in the Supplementary Material.

\subsection{Real Data Analysis}
We further evaluate the proposed joint correction framework in a semi-synthetic experiment based on the \texttt{credit\_data} dataset from the R package \texttt{modeldata} \citep{Credit_data}. This dataset contains the binary credit status of 4455 individuals. Continuous variables are standardized to unit variance, and categorical covariates are encoded as dummy variables. 
We  removed the insignificant variables identified through probit model fitting. After preprocessing and variable selection, the analysis includes 4,039 observations and 17 covariates. As calculating the MSE requires the true parameters, we first obtain parameter estimates via probit regression to serve as their proxies. Subsequently, using these benchmark estimates and the covariates, we generate the corresponding response variables. 
To assess parameter estimation and empirical coverage probability, we add Gaussian noise to the continuous covariates, with error variances independently drawn from a uniform distribution on $[0.2, 0.4]$. We obtain perturbed responses using a randomized response mechanism to mimic privacy protection.
We use the same parameter settings as in the simulation. For each setting, we conduct 100 paired repetitions, using the same clean responses within each pair.

Figure 4 shows that joint correction achieves lower MSEs for the coefficients than the y-corrected method in 21 of the 24 privacy settings, with particularly clear improvements at moderate and larger privacy budgets. The proposed method also maintains relatively high coverage probability across the examined settings, further validating the effectiveness of the proposed method.

\begin{figure}[htbp]
    \centering
    \includegraphics[width=1\linewidth]{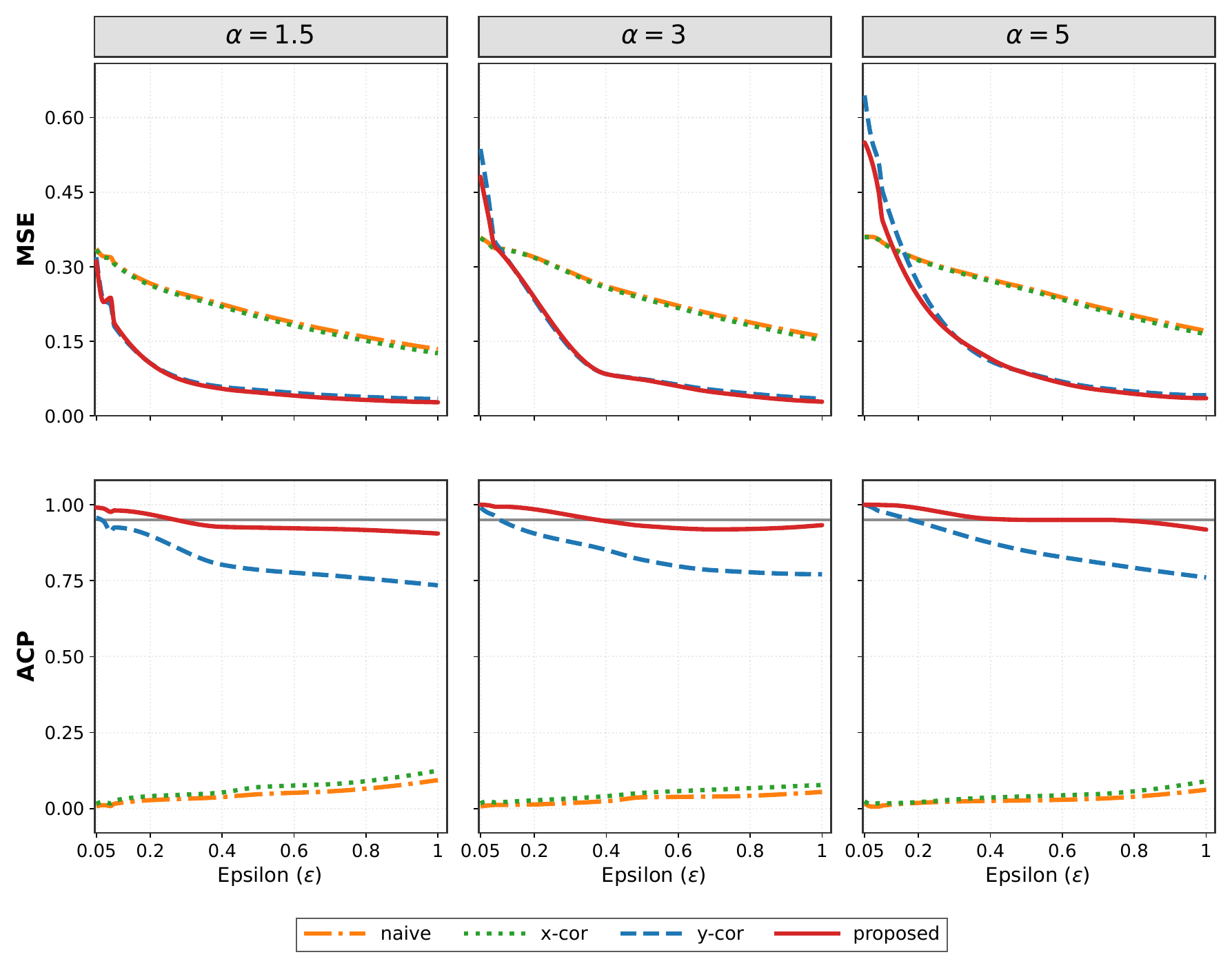}
    \caption{MSE and ACP of four estimation approaches in the semi-synthetic German Credit experiment: the naive  estimator $\widehat{\boldsymbol{\beta}}_{\text{naive}}$ (dot-dash), the x-corrected only method $\widehat{\boldsymbol{\beta}}_{\text{x-cor}}$ (dotted), the y-corrected only method $\widehat{\boldsymbol{\beta}}_{\text{y-cor}}$ (dashed), and the proposed  method $\widehat{\boldsymbol{\beta}}_{\text{pro}}$ (solid).}
    \label{fig:real_Data_MSE_ACP_Results}
\end{figure}

\section{Conclusions}
We develop a likelihood framework for GLMs with privatized responses and covariate measurement error. Without replicate measurements, bootstrap PCR provides a working approximation to the measurement error covariance. 
Under R\'{e}nyi DP, we adopt T-optimality to identify the reporting probability within the symmetric mechanism class and establish asymptotic estimation and inference results.
Simulations and a semi-synthetic real data analysis show that our method generally improves coefficient estimation while maintaining relatively high empirical coverage.

\section*{Acknowledgments}

{This work is supported by  National Key R\&D Program of China (No. 2024YFA1015700) and National Natural Science Foundation of China (No.  12471263, 12571300 \& 12631010), Ministry of Education Humanities and Social Sciences Project (24YJC910013), Shanghai Soft Science Project (26692106700) and Xiaomi
Young Talents Program, China.}

\bibliography{aaai2027}

\clearpage
\onecolumn
\appendix
\numberwithin{equation}{section}
\setcounter{figure}{0}
\renewcommand{\thefigure}{S\arabic{figure}}

\begin{center}
{\LARGE\bf Supplementary Material}
\end{center}
\vspace{1em}

\section{Additional Proofs}

\subsection{Proof of Coordinatewise monotonicity}
\begin{restatedmonotonicity}[Coordinatewise monotonicity]
On $0<p_{01}<p_{11}<1$, if $0<\sum_{i=1}^n\|\mathbb E\{G'(\boldsymbol\beta^\top\boldsymbol X_i^*)\boldsymbol X_i^*\mid\boldsymbol X_i\}\|^2<\infty$, then $\mathbf T(\boldsymbol\beta;p_{00},p_{11})$ is strictly increasing in each reporting probability. Hence it has no local maximizer in the interior of $\mathcal R_{\rm RDP}$.
\end{restatedmonotonicity}

\begin{proof}
Since $p_{01}=1-p_{00}$ and $0<p_{01}<p_{11}<1$, we have
$0<p_i(\boldsymbol\beta)<1$.
Writing the trace criterion in the original variables gives
\[
\mathbf T(\boldsymbol\beta;p_{00},p_{11})
=\frac1n\sum_{i=1}^n
\frac{(p_{00} + p_{11} - 1)^2}{p_i(\boldsymbol\beta)
[1-p_i(\boldsymbol\beta)]}
\left\|\E\{G'(\boldsymbol\beta^\top\boldsymbol X_i^*)
\boldsymbol X_i^*\mid\boldsymbol X_i\}\right\|^2.
\]
To prove that the optimal parameters $(p_{00}^*, p_{11}^*)$ maximizing $\mathbf{T}(\boldsymbol{\beta}; p_{00}, p_{11})$ lie on the boundary of the feasible region $\mathcal{R}_{\mathrm{RDP}}$,
we demonstrate that the second-order partial derivatives are strictly positive.

For notational simplicity, let $c_i(\boldsymbol{\beta}) = \mathbb{E}[ G(\boldsymbol{\beta}^{\top} \boldsymbol{X}_i^*) \mid \boldsymbol{X}_i ] \in \mathbb{R}$. 
Note that $p_i(\boldsymbol\beta) = (1 - p_{00}) + (p_{00} + p_{11} - 1)  c_i(\boldsymbol{\beta})$. First, we take the partial derivatives of $\mathbf{T}(\boldsymbol{\beta}; p_{00}, p_{11})$ with respect to $p_{00}$:
\begin{align*}
    \frac{\partial \mathbf{T}}{\partial p_{00}} =
    & \frac{1}{n} \sum_{i=1}^{n} \frac{(p_{00} + p_{11} - 1) \left[2p_i(\boldsymbol\beta) (1 - p_i(\boldsymbol\beta)) + (p_{00} + p_{11} - 1)(1 - 2p_i(\boldsymbol\beta))(1 - c_i(\boldsymbol{\beta}))\right]} {[p_i(\boldsymbol\beta) (1 - p_i(\boldsymbol\beta))]^2} 
     \cdot \left\|\E\{G'(\boldsymbol\beta^\top\boldsymbol X_i^*)
    \boldsymbol X_i^*\mid\boldsymbol X_i\}\right\|^2.
\end{align*}
Differentiating again with respect to $p_{00}$ yields:
\begin{align*}
    \frac{\partial^2 \mathbf{T}}{\partial p_{00}^2} =
    & \frac{2}{n} \sum_{i=1}^n \Big\{ \left[ p_i(\boldsymbol\beta)(1-p_i(\boldsymbol\beta)) + (p_{00} + p_{11} - 1)(1 - 2p_i(\boldsymbol\beta))(1 - c_i(\boldsymbol\beta)) \right]^2 \\
    &+ (p_{00} + p_{11} - 1)^2 p_i(\boldsymbol\beta)(1-p_i(\boldsymbol\beta)) (1 - c_i(\boldsymbol\beta))^2 \Big\}
    \cdot \frac{\left\|\E\{G'(\boldsymbol\beta^\top\boldsymbol X_i^*)\boldsymbol X_i^*\mid\boldsymbol X_i\}\right\|^2}{\left[ p_i(\boldsymbol\beta)(1-p_i(\boldsymbol\beta)) \right]^3}
\end{align*}
Since $p_i(\boldsymbol\beta) \in (0,1)$ within the feasible region, $p_i(\boldsymbol\beta)(1-p_i(\boldsymbol\beta)) > 0$. The term inside the curly brackets is a sum of squares and strictly positive terms. Thus, ${\partial^2 \mathbf{T}}/{\partial p_{00}^2} > 0$, implying that ${\partial \mathbf{T}}/{\partial p_{00}}$ is strictly increasing with respect to $p_{00}$. Moreover, when $p_{00} = 1 - p_{11}$, we have $\partial \mathbf{T}(\boldsymbol{\beta}; 1 - p_{11}, p_{11}) / \partial p_{00} = 0$. Since $p_{00} > 1 - p_{11}$ holds in the feasible region, it follows that $\mathbf{T}(\boldsymbol{\beta}; p_{00}, p_{11})$ is an increasing function of $p_{00}$.

Similarly, differentiating $\mathbf{T}$ with respect to $p_{11}$ yields a similar strictly positive second derivative:
\begin{align*}
    \frac{\partial^2 \mathbf{T}}{\partial p_{11}^2} =
    & \frac{2}{n} \sum_{i=1}^n \Big\{ \left[ p_i(\boldsymbol\beta)(1-p_i(\boldsymbol\beta)) - (p_{00} + p_{11} - 1)(1 - 2p_i(\boldsymbol\beta))c_i(\boldsymbol\beta) \right]^2 \\
    &+(p_{00} + p_{11} - 1)^2 p_i(\boldsymbol\beta)(1-p_i(\boldsymbol\beta)) c_i^2(\boldsymbol\beta) \Big\} \frac{\left\|\E\{G'(\boldsymbol\beta^\top\boldsymbol X_i^*)\boldsymbol X_i^*\mid\boldsymbol X_i\}\right\|^2}{\left[ p_i(\boldsymbol\beta)(1-p_i(\boldsymbol\beta)) \right]^3} > 0.
\end{align*}
Therefore, $T$ is strictly increasing in each reporting
probability throughout the interior of the feasible region. Hence no interior point can be a
local maximizer, and any attained maximizer must
lie on its boundary.
\end{proof}

\subsection{Proof of Optimal symmetric randomized response}
\begin{restatedoptimal}[Optimal symmetric randomized response]
Let $\alpha>1$, $\varepsilon>0$, and suppose the nondegeneracy condition of Lemma~\ref{boundary} holds. The unique maximizer of
$\mathbf T(\boldsymbol{\beta};p,p)$ over
$p\in\mathcal R_{\rm sym}$ is
$
p^*=k^*/(1+k^*),
$
where $k^*>1$ is the unique solution of
\begin{equation}\label{eq:appendix-characteristic}
k^\alpha+k^{1-\alpha}
-(1+k)\exp\{(\alpha-1)\varepsilon\}=0.
\end{equation}
\end{restatedoptimal}
\begin{proof}

Under $p_{00}=p_{11}=p\in(1/2,1)$, put
\[
k=\frac{p}{1-p}>1,
\qquad
p=\frac{k}{1+k}.
\]
The two directed R\'enyi-DP constraints coincide and reduce to
\[
\frac{k^\alpha+k^{1-\alpha}}{1+k}
\leq \exp\{(\alpha-1)\varepsilon\}.
\]
Equivalently, $f(k)\leq0$, where
\[
f(k)=k^\alpha+k^{1-\alpha}
-(1+k)\exp\{(\alpha-1)\varepsilon\}.
\]
Now
\[
f(1)=2-2\exp\{(\alpha-1)\varepsilon\}<0,
\qquad
f(k)\rightarrow\infty
\quad(k\rightarrow\infty),
\]
and
\[
f''(k)=\alpha(\alpha-1)k^{\alpha-2}
+\alpha(\alpha-1)k^{-\alpha-1}>0.
\]
Moreover,
\[
f'(1)=1-\exp\{(\alpha-1)\varepsilon\}<0,
\qquad
f'(k)\rightarrow\infty.
\]
Hence $f$ first decreases and then increases and has exactly one root
$k^*>1$. The symmetric feasible set is therefore $1<k\leq k^*$,
or equivalently
\[
\frac12<p\leq\frac{k^*}{1+k^*}.
\]
By Lemma \ref{boundary}, $\mathbf T(\boldsymbol\beta;p,p)$ is strictly increasing in $p$.
Its unique maximizer over the symmetric feasible class is consequently
$p^*=k^*/(1+k^*)$.

\end{proof}

\subsection{Proof of Oracle and plug-in likelihood inference}
\begin{restatedinference}[Oracle and plug-in likelihood inference]
Let $Z_i=(\boldsymbol X_i,Y_i)$ be i.i.d., and treat
$0<p_{01}<p_{11}<1$ as fixed design constants. 
Retain the notation
$\ell_i(\boldsymbol\beta,\boldsymbol\zeta)$,
$\ell_n(\boldsymbol\beta,\boldsymbol\zeta)$, and
$\boldsymbol s_i(\boldsymbol\beta,\boldsymbol\zeta)$
from the main text.
In the oracle case, set $\widetilde{\boldsymbol\zeta}=\boldsymbol\zeta_0$ and 
in the plug-in case, set
$\widetilde{\boldsymbol\zeta}=\widehat{\boldsymbol\zeta}$.
Assume that
\begin{enumerate}[label=(A\arabic*)]
\item $\Theta\subset\mathbb R^d$ is compact,
$\boldsymbol\beta_*$ is an interior point, and the population criterion
\[
\boldsymbol\beta\mapsto
\E\ell_i(\boldsymbol\beta,\boldsymbol\zeta_0)
\]
has $\boldsymbol\beta_*$ as its unique well-separated maximizer.

\item Uniformly on $\Theta$,
\[
\sup_{\boldsymbol\beta\in\Theta}
\left|
\ell_n(\boldsymbol\beta,\widetilde{\boldsymbol\zeta})
-
\E\ell_i(\boldsymbol\beta,\boldsymbol\zeta_0)
\right|
\xrightarrow{p}0.
\]
The estimator is an interior approximate maximizer satisfying
\[
\ell_n(\widehat{\boldsymbol\beta},\widetilde{\boldsymbol\zeta})
\geq
\sup_{\boldsymbol\beta\in\Theta}
\ell_n(\boldsymbol\beta,\widetilde{\boldsymbol\zeta})
-o_{\mathbb P}(1),
\]
and
\[
\left\|
n^{-1}\sum_{i=1}^n
\boldsymbol s_i(\widehat{\boldsymbol\beta},
\widetilde{\boldsymbol\zeta})
\right\|
=o_{\mathbb P}(n^{-1/2}).
\]
\item On a product neighborhood of
$(\boldsymbol\beta_*,\boldsymbol\zeta_0)$, the score is continuously
differentiable in both arguments. Its derivatives have integrable envelopes, and uniform laws of large numbers hold for both derivative matrices.
\item At the truth,
\[
\mathbb E\{
\boldsymbol s_i(\boldsymbol\beta_*,\boldsymbol\zeta_0)
\}
=
\boldsymbol 0,
\]
\[
\boldsymbol H
=
-\mathbb E\left[
\left.
\frac{\partial
\boldsymbol s_i(\boldsymbol\beta,\boldsymbol\zeta)}
{\partial\boldsymbol\beta^\top}
\right|_{(\boldsymbol\beta,\boldsymbol\zeta)
=(\boldsymbol\beta_*,\boldsymbol\zeta_0)}
\right]
\]
is positive definite, and
\[
\boldsymbol J
=
\mathbb E\left[
\boldsymbol s_i(\boldsymbol\beta_*,\boldsymbol\zeta_0)
\boldsymbol s_i(\boldsymbol\beta_*,\boldsymbol\zeta_0)^\top
\right]
\]
is finite. Moreover,
\[
\boldsymbol B
=
\mathbb E\left[
\left.
\frac{\partial
\boldsymbol s_i(\boldsymbol\beta,\boldsymbol\zeta)}
{\partial\boldsymbol\zeta^\top}
\right|_{(\boldsymbol\beta,\boldsymbol\zeta)
=(\boldsymbol\beta_*,\boldsymbol\zeta_0)}
\right]
\]
is finite.
\item In the plug-in case, assume that
$\widehat{\boldsymbol\zeta}$ is asymptotically linear:
\[
\sqrt n(\widehat{\boldsymbol\zeta}-\boldsymbol\zeta_0)
=
n^{-1/2}\sum_{i=1}^n
\boldsymbol\psi_\zeta(Z_i)+o_{\mathbb P}(1),
\]
where $\boldsymbol\psi_\zeta(Z_i)$ is the influence function of
$\widehat{\boldsymbol\zeta}$, has the same dimension as
$\boldsymbol\zeta$, and represents the first-order contribution of
$Z_i$ to its estimation error. 
Assume
\[
\mathbb E\{\boldsymbol\psi_\zeta(Z_i)\}=\boldsymbol 0,
\]
and that
\[
\left(
\boldsymbol s_i(\boldsymbol\beta_*,\boldsymbol\zeta_0)^\top,
\boldsymbol\psi_\zeta(Z_i)^\top
\right)^\top
\]
has a finite second moment and satisfies a joint central limit theorem.
\item If a $K_n$-point quadrature criterion is used, its uniform
criterion error is $o_{\mathbb P}(1)$, its local average-score error is
$o_{\mathbb P}(n^{-1/2})$, and its local average-Hessian and average
nuisance-score derivative errors are $o_{\mathbb P}(1)$. These
conditions concern $K_n$, which may need to increase with $n$.
\end{enumerate}
Then $\widehat{\boldsymbol\beta}\xrightarrow{p}\boldsymbol\beta_*$. In the
oracle case,
\[
\sqrt n(\widehat{\boldsymbol\beta}-\boldsymbol\beta_*)
\xrightarrow{d}N(0,\boldsymbol H^{-1}\boldsymbol J\boldsymbol H^{-\top}).
\]
In the plug-in case,
\[
\sqrt n(\widehat{\boldsymbol\beta}-\boldsymbol\beta_*)
\xrightarrow{d}
N\left(
\boldsymbol 0,
\boldsymbol H^{-1}
\operatorname{Var}\left\{
\boldsymbol s_i(\boldsymbol\beta_*,\boldsymbol\zeta_0)
+
\boldsymbol B\boldsymbol\psi_\zeta(Z_i)
\right\}
\boldsymbol H^{-\top}
\right).
\]
When the exact conditional likelihood is correctly specified, so that
\[
Y_i\mid\boldsymbol X_i
\sim
\operatorname{Bernoulli}
\{p_i(\boldsymbol\beta_*,\boldsymbol\zeta_0)\},
\]
the information identity gives $\boldsymbol J=\boldsymbol H$. Hence the
oracle covariance is $\boldsymbol H^{-1}$.
For the exact conditional likelihood, define the conditional empirical
Fisher information by
\[
\mathbf I_n(\boldsymbol\beta,\boldsymbol\zeta)
=
-\frac1n\sum_{i=1}^n
\mathbb E_{\boldsymbol\beta,\boldsymbol\zeta}
\left[
\frac{\partial
\boldsymbol s_i(\boldsymbol\beta,\boldsymbol\zeta)}
{\partial\boldsymbol\beta^\top}
\Bigm|
\boldsymbol X_i
\right].
\]
Under Conditions A1--A4 and consistency,
\[
\mathbf I_n(\widehat{\boldsymbol\beta},\boldsymbol\zeta_0)
\xrightarrow{p}\boldsymbol H.
\]
Therefore, in the correctly specified oracle case,
\[
\mathbf I_n(\widehat{\boldsymbol\beta},\boldsymbol\zeta_0)^{-1}
\xrightarrow{p}\boldsymbol H^{-1}.
\]
\end{restatedinference}

\begin{proof}
The argmax theorem applied to (A1)--(A2) gives
$\widehat{\boldsymbol\beta}\xrightarrow{p}\boldsymbol\beta_*$. In the
plug-in case, (A5) also gives
$\widehat{\boldsymbol\zeta}\xrightarrow{p}\boldsymbol\zeta_0$.

Apply the integral form of Taylor's theorem to the average score between
$(\boldsymbol\beta_*,\boldsymbol\zeta_0)$ and
$(\widehat{\boldsymbol\beta},\widetilde{\boldsymbol\zeta})$.
By (A3), consistency, and (A6), the average derivative with respect to
$\boldsymbol\beta$ converges to $-\boldsymbol H$, while the average
derivative with respect to $\boldsymbol\zeta$ converges to $\boldsymbol B$.
The approximate score equation therefore yields
\begin{align*}
\sqrt n(\widehat{\boldsymbol\beta}-\boldsymbol\beta_*)
=\boldsymbol H^{-1}\Bigg[\frac1{\sqrt n}\sum_{i=1}^n
\boldsymbol s_i(\boldsymbol\beta_*,\boldsymbol\zeta_0)+\boldsymbol B\sqrt n
(\widetilde{\boldsymbol\zeta}-\boldsymbol\zeta_0)\Bigg]+\op(1).
\end{align*}
The second term vanishes in the oracle case. The multivariate central limit
theorem and Slutsky's theorem give the oracle limit. Substituting (A5) gives
the asserted plug-in influence function and covariance.

Conditional on $\boldsymbol X_i$,
\begin{align*}
\boldsymbol s_i(\boldsymbol\beta_*,\boldsymbol\zeta_0)
&=
\frac{
Y_i-p_i(\boldsymbol\beta_*,\boldsymbol\zeta_0)}
{
p_i(\boldsymbol\beta_*,\boldsymbol\zeta_0)
\{1-p_i(\boldsymbol\beta_*,\boldsymbol\zeta_0)\}}
\nabla_{\boldsymbol\beta}
p_i(\boldsymbol\beta_*,\boldsymbol\zeta_0),
\operatorname{Var}\{
\boldsymbol s_i(\boldsymbol\beta_*,\boldsymbol\zeta_0)
\mid\boldsymbol X_i\}
=
\frac{
\nabla_{\boldsymbol\beta}
p_i(\boldsymbol\beta_*,\boldsymbol\zeta_0)
\nabla_{\boldsymbol\beta}
p_i(\boldsymbol\beta_*,\boldsymbol\zeta_0)^\top}
{
p_i(\boldsymbol\beta_*,\boldsymbol\zeta_0)
\{1-p_i(\boldsymbol\beta_*,\boldsymbol\zeta_0)\}}.
\end{align*}
Differentiation under the conditional expectation gives the same matrix for
$-\E(\partial\boldsymbol s_i/\partial\boldsymbol\beta^\top
\mid\boldsymbol X_i)$. Taking expectations gives $\boldsymbol J=\boldsymbol H$ and proves the
information identity.
Finally, the uniform law of large numbers in (A3) and the consistency of
$\widehat{\boldsymbol\beta}$ imply
\[
\mathbf I_n(\widehat{\boldsymbol\beta},\boldsymbol\zeta_0)
\xrightarrow{p}\boldsymbol H.
\]
Since $\boldsymbol H$ is positive definite, the continuous mapping
theorem gives
\[
\mathbf I_n(\widehat{\boldsymbol\beta},\boldsymbol\zeta_0)^{-1}
\xrightarrow{p}\boldsymbol H^{-1}.
\]
\end{proof}

\section{Additional Experiments}
\subsection{Comparison with Randomized-Response-Aware Regression Calibration}
To provide an additional benchmark that accounts for both response perturbation and covariate measurement error, we consider randomized-response-aware regression calibration (RR-aware RC). Let
$\mathbb{E}(\boldsymbol{X}_i^*\mid \boldsymbol{X}_i)$ denote the conditional mean of the latent covariates. Under the symmetric randomized response mechanism with $p_{00}=p_{11}=p$, the RC working probability is
\begin{equation}
q_i^{\mathrm{RC}}(\boldsymbol{\beta})
=(1-p)+(2p-1)G(\boldsymbol{\beta}^{\top} \mathbb{E}(\boldsymbol{X}_i^*\mid \boldsymbol{X}_i)).
\end{equation}
The RC estimator maximizes the corresponding Bernoulli log-likelihood.

Unlike the proposed method, which integrates the nonlinear response function over the conditional distribution of $\boldsymbol{X}^*$, RC replaces the latent covariates by their conditional means. Both methods use the same randomized response probabilities and the same working measurement error covariance within each experimental setting.
\begin{figure}[htbp]
    \centering
    \includegraphics[width=0.6\textwidth]
    {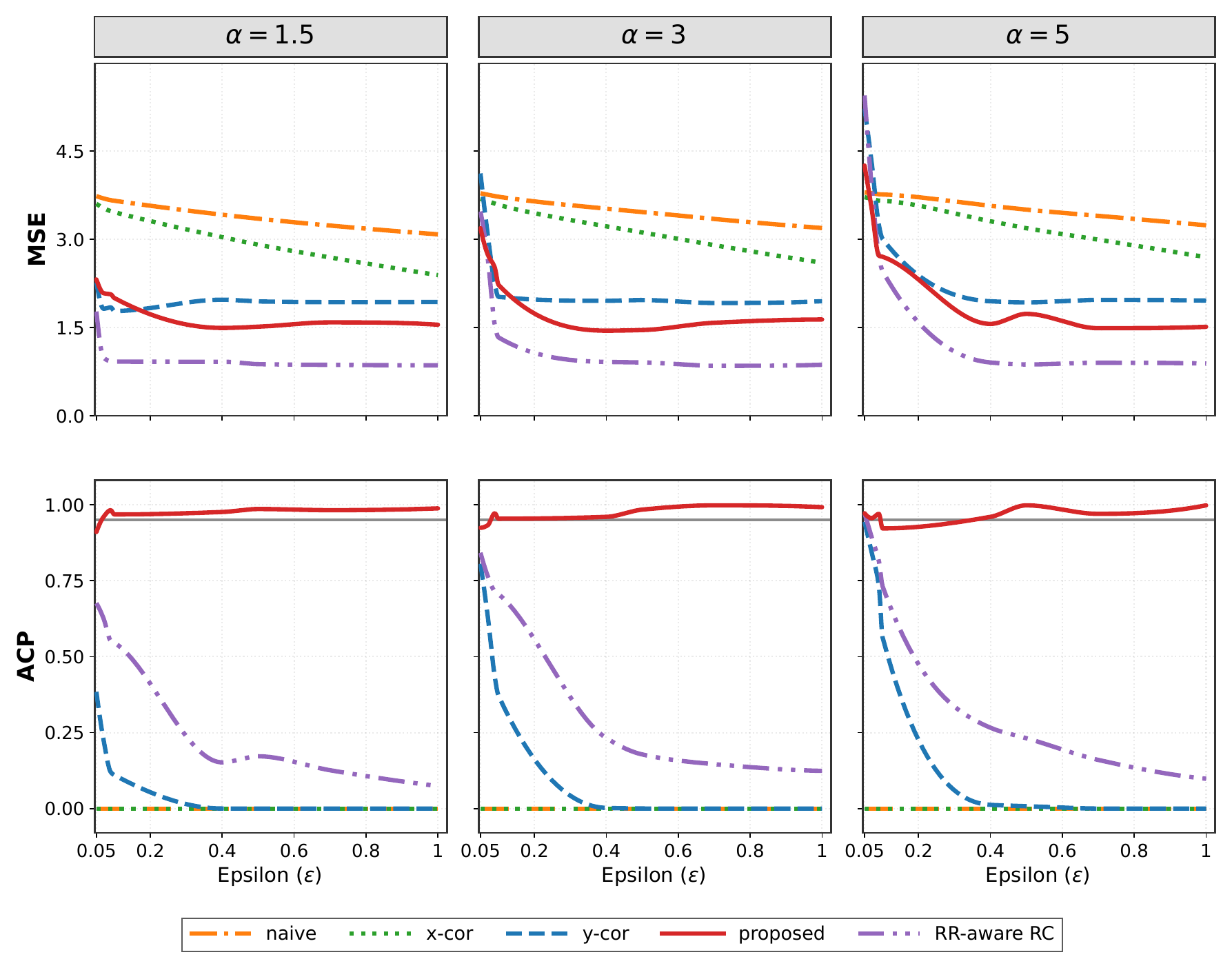}
    \caption{MSE and ACP of five estimation approaches for the probit model: the naive  estimator $\widehat{\boldsymbol{\beta}}_{\text{naive}}$ (dot-dash), the x-corrected only method $\widehat{\boldsymbol{\beta}}_{\text{x-cor}}$ (dotted), the y-corrected only method $\widehat{\boldsymbol{\beta}}_{\text{y-cor}}$ (dashed), $\widehat{\boldsymbol{\beta}}_{\text{rc}}$ (dot-dot-dash), and the proposed  method $\widehat{\boldsymbol{\beta}}_{\text{pro}}$ (solid).}
    \label{fig:rc_probit}
\end{figure}

\begin{figure}[htbp]
    \centering
    \includegraphics[width=0.6\textwidth]
    {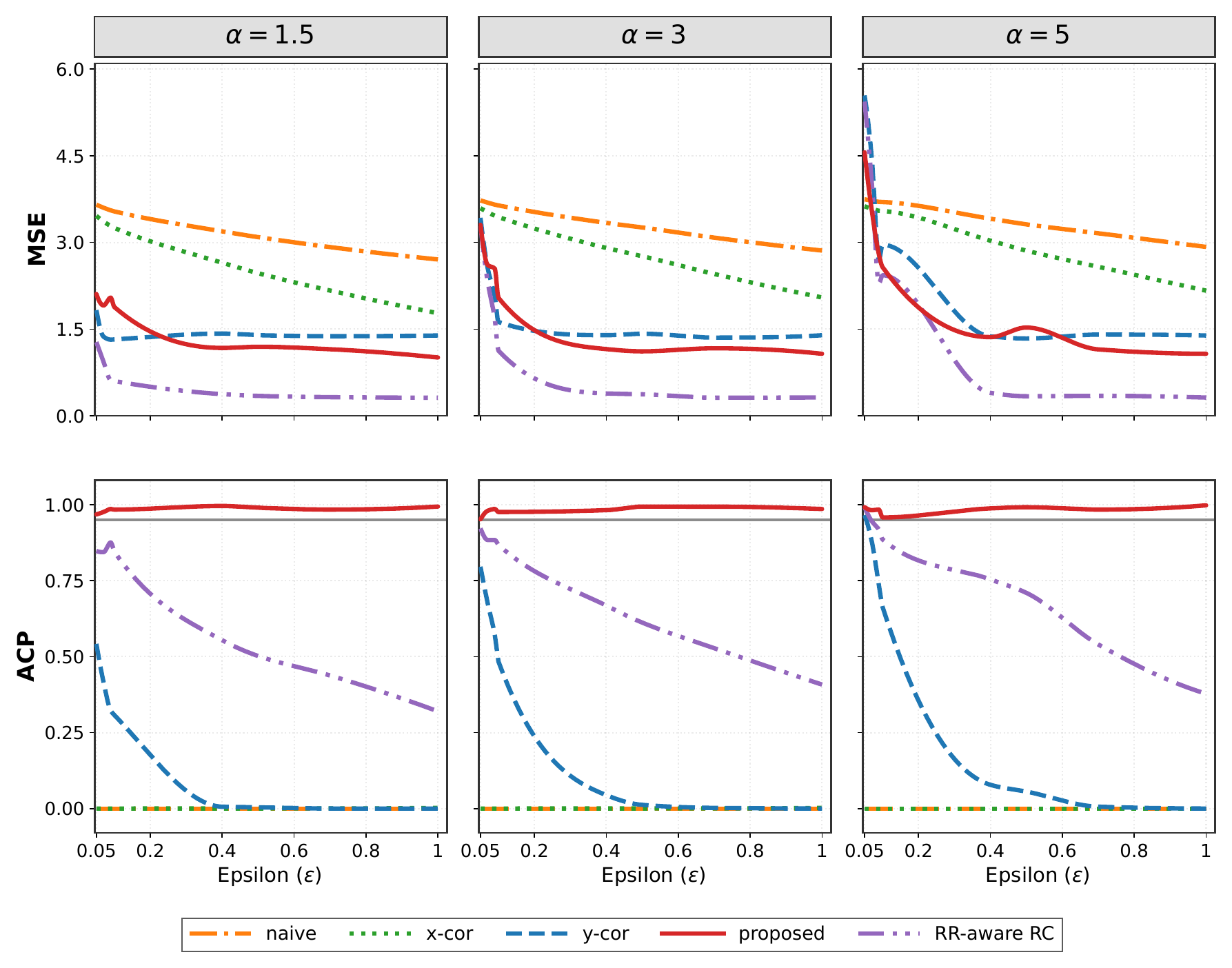}
    \caption{MSE and ACP of five estimation approaches for the logistic model: the naive  estimator $\widehat{\boldsymbol{\beta}}_{\text{naive}}$ (dot-dash), the x-corrected only method $\widehat{\boldsymbol{\beta}}_{\text{x-cor}}$ (dotted), the y-corrected only method $\widehat{\boldsymbol{\beta}}_{\text{y-cor}}$ (dashed), $\widehat{\boldsymbol{\beta}}_{\text{rc}}$ (dot-dot-dash), and the proposed  method $\widehat{\boldsymbol{\beta}}_{\text{pro}}$ (solid).}
    \label{fig:rc_logistic}
\end{figure}

\begin{figure}[htbp]
    \centering
    \includegraphics[width=0.6\textwidth]
    {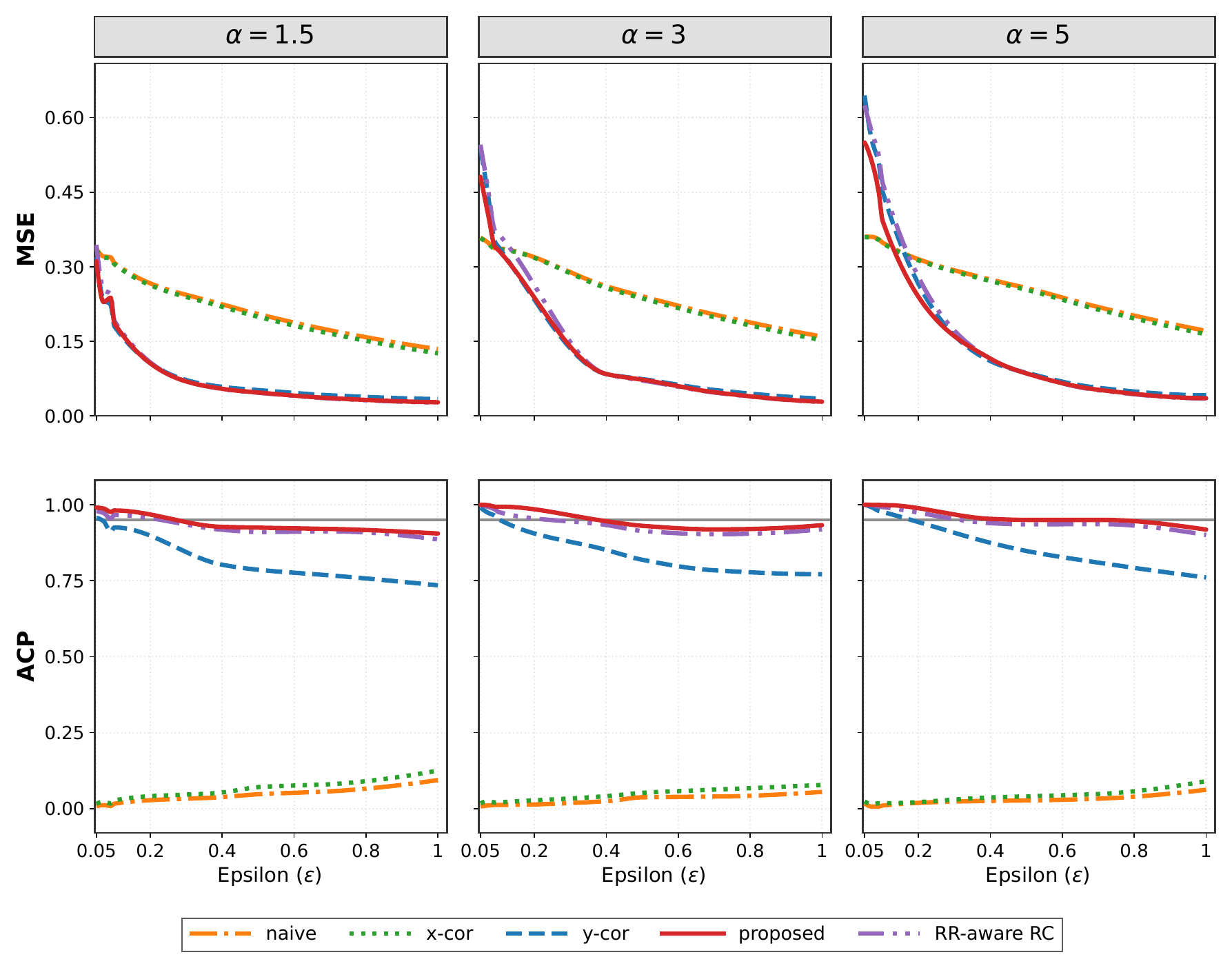}
        \caption{MSE and ACP of five estimation approaches in the semi-synthetic German Credit experiment: the naive  estimator $\widehat{\boldsymbol{\beta}}_{\text{naive}}$ (dot-dash), the x-corrected only method $\widehat{\boldsymbol{\beta}}_{\text{x-cor}}$ (dotted), the y-corrected only method $\widehat{\boldsymbol{\beta}}_{\text{y-cor}}$ (dashed), $\widehat{\boldsymbol{\beta}}_{\text{rc}}$ (dot-dot-dash), and the proposed  method $\widehat{\boldsymbol{\beta}}_{\text{pro}}$ (solid).}
    \label{fig:rc_credit}
\end{figure}

Figures~\ref{fig:rc_probit}--\ref{fig:rc_credit} present comparisons among the five estimators. The proposed method generally improves coefficient recovery relative to methods that neglect one or both sources of perturbation. RR-aware RC offers a competitive approximation based on conditional means and attains lower coefficient MSE in a number of simulation settings. Despite the MSE advantage of RR-aware RC, the proposed method maintains empirical ACP near or above the nominal level in the probit and logistic simulations, where the coverage of RR-aware RC is substantially lower. The lower MSE of RR-aware RC in some settings may reflect reduced variability from its conditional mean approximation when the sample size is limited. However, by retaining the conditional distribution of the latent covariates in the likelihood, the proposed method provides theoretical correction and achieves more reliable coverage of the conditional Fisher intervals in these simulations.

\subsection{Additional Robustness Experiments}
The following additional numerical experiments adopt the probit link function and baseline data-generating process introduced in Section 4.1, while we separately alter one key model specification in each setting to further investigate finite-sample performance and robustness.

\subsubsection{Comparison of Inference Performance: Known $\Sigma_u$ versus Estimated $\widehat{\Sigma}_u$}

\begin{figure}[htbp]
    \centering
    \includegraphics[width=0.6\textwidth]{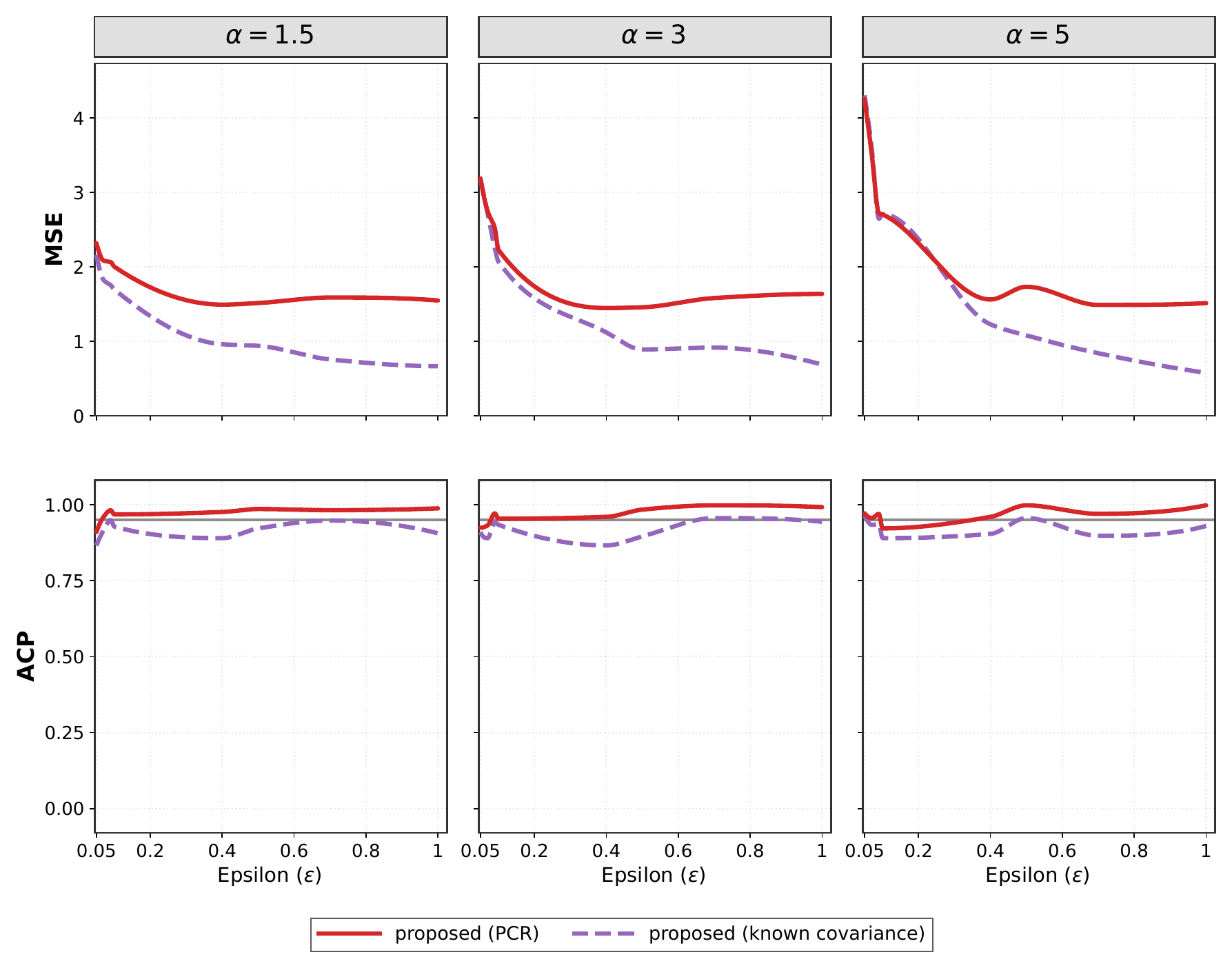}
    \caption{The MSE and ACP under True $\Sigma_u$ and Estimated $\widehat{\Sigma}_u$}
    \label{fig:sigamu_true_est} 
\end{figure}

Section~2.4 of the main paper describes how we estimate the measurement
error covariance using a bootstrap principal component regression (PCR). To assess
the effect of this estimation step, we fit the proposed model to the
same perturbed observations using either the known covariance
$\boldsymbol\Sigma_u$ or its PCR estimate $\widehat{\boldsymbol\Sigma}_u$.
As shown in Figure~\ref{fig:sigamu_true_est}, estimating the covariance
generally increases MSE. Even when the covariance is unknown, the
proposed method maintains average coverage close to the nominal level,
although the confidence intervals are wider on average.

\subsubsection{Robustness to Heavy-Tailed Covariates}

To assess robustness to departures from normality, we generate the
latent covariates from multivariate $t$ distributions with 8, 10, or 12
degrees of freedom and retain the Gaussian working model for estimation.
For each observation, we draw a covariate vector $\boldsymbol Z_i$
from the baseline Gaussian distribution and an independent
$Q_i\sim\chi^2_\nu$. Setting
$\boldsymbol X_i^*=\boldsymbol Z_i\sqrt{(\nu-2)/Q_i}$ preserves the
baseline covariance for each $\nu\in\{8,10,12\}$.

\begin{figure}[htbp]
\centering
\begin{subfigure}{0.32\textwidth}
    \centering
    \includegraphics[width=\linewidth]{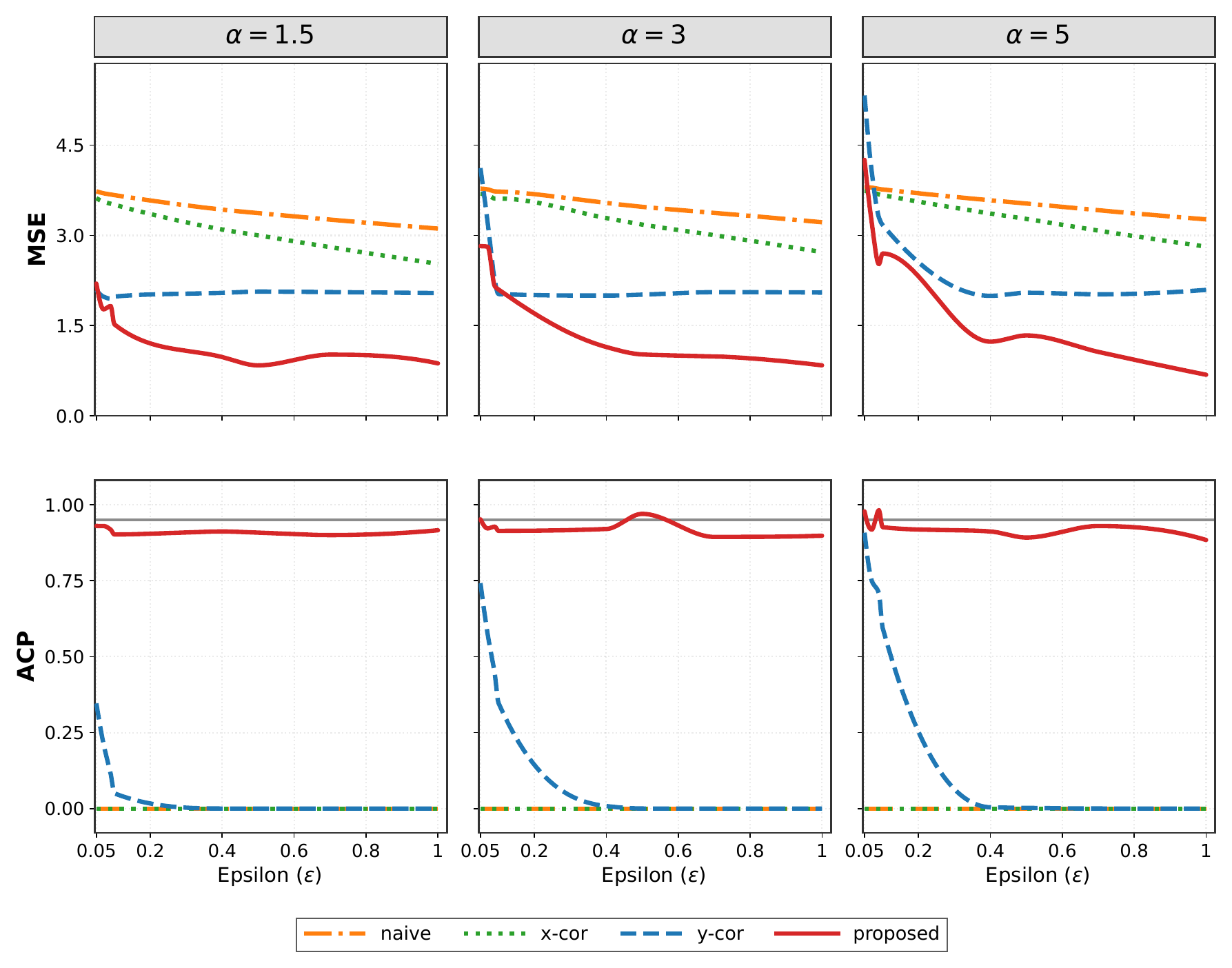}
    \caption{$\nu=8$}
    \label{fig:xt8}
\end{subfigure}
\hfill
\begin{subfigure}{0.32\textwidth}
    \centering
    \includegraphics[width=\linewidth]{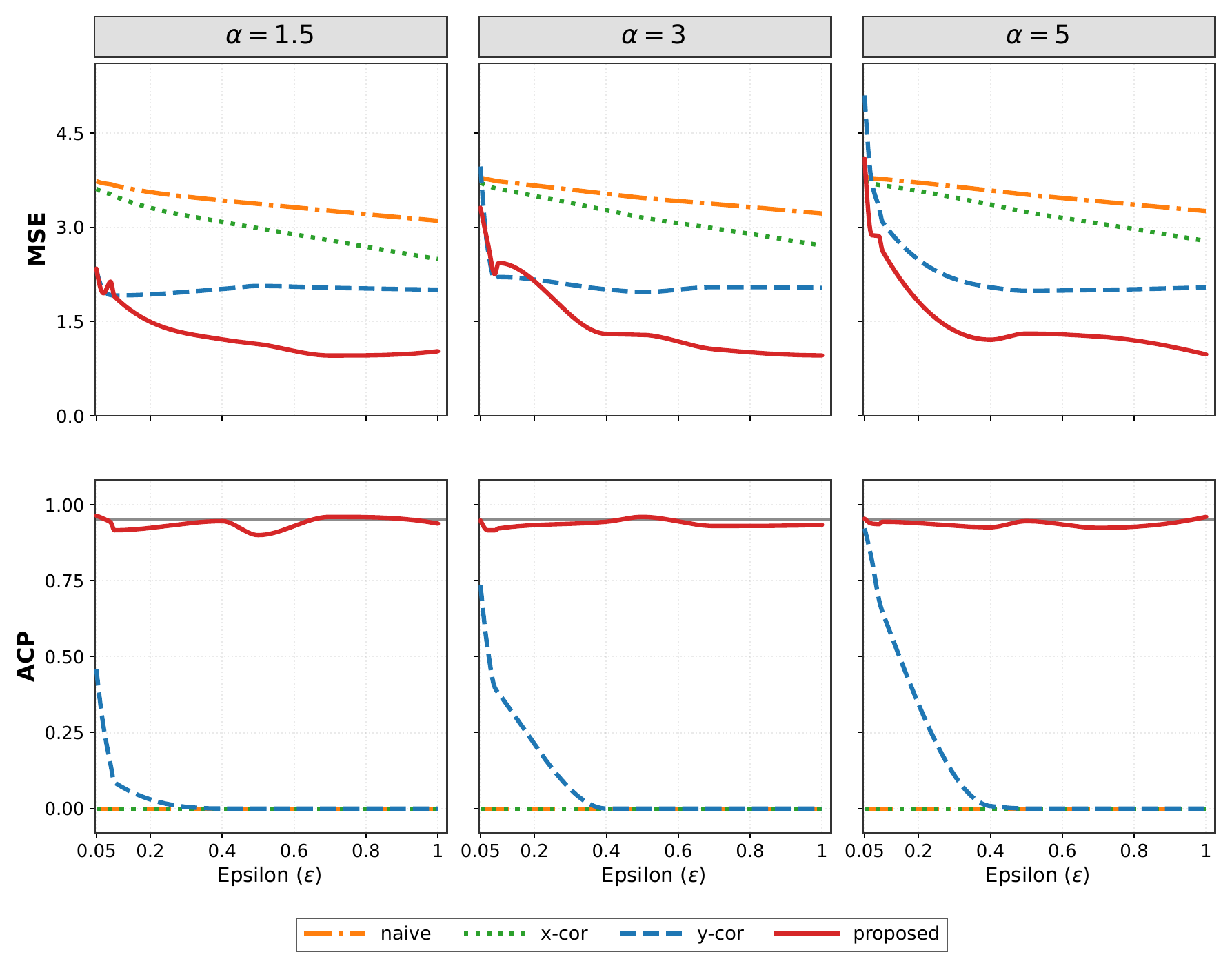}
    \caption{$\nu=10$}
    \label{fig:xt10}
\end{subfigure}
\hfill
\begin{subfigure}{0.32\textwidth}
    \centering
    \includegraphics[width=\linewidth]{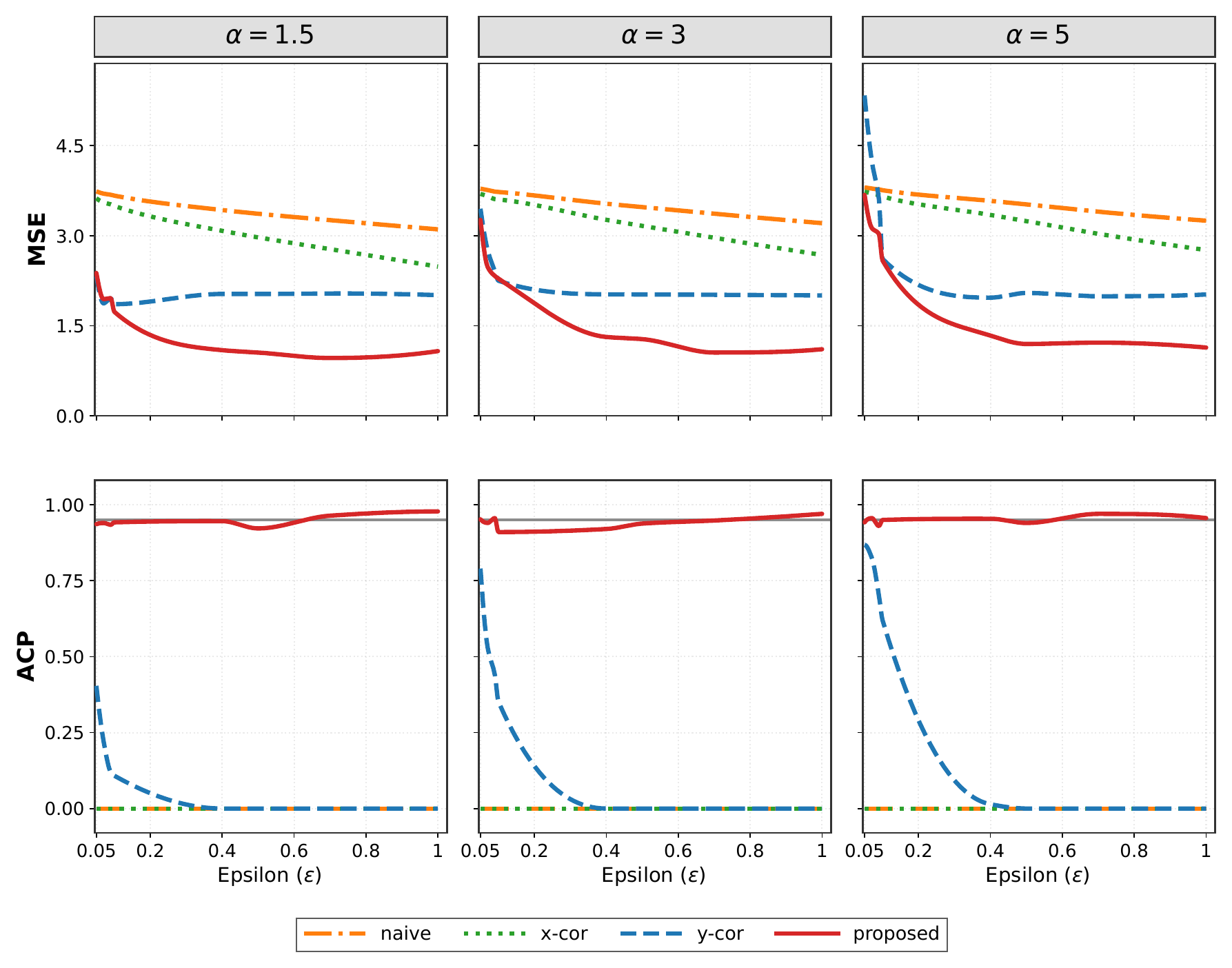}
    \caption{$\nu=12$}
    \label{fig:xt12}
\end{subfigure}

\caption{Probit simulations with multivariate $t$ covariates. Each panel compares the four main estimators at a fixed number of degrees of freedom.}
\label{fig:x-t}
\end{figure}

As shown in Figure~\ref{fig:x-t}, the proposed method achieves the
lowest average MSE among the four estimators at each of the three
degrees of freedom. Coverage is modestly lower under heavier tails
and approaches the nominal 95\% level as $\nu$ increases.

\subsubsection{Robustness to Misspecified Diagonal Measurement Error Covariance}
\begin{figure}[htbp]
    \centering
    \includegraphics[width=0.6\textwidth]{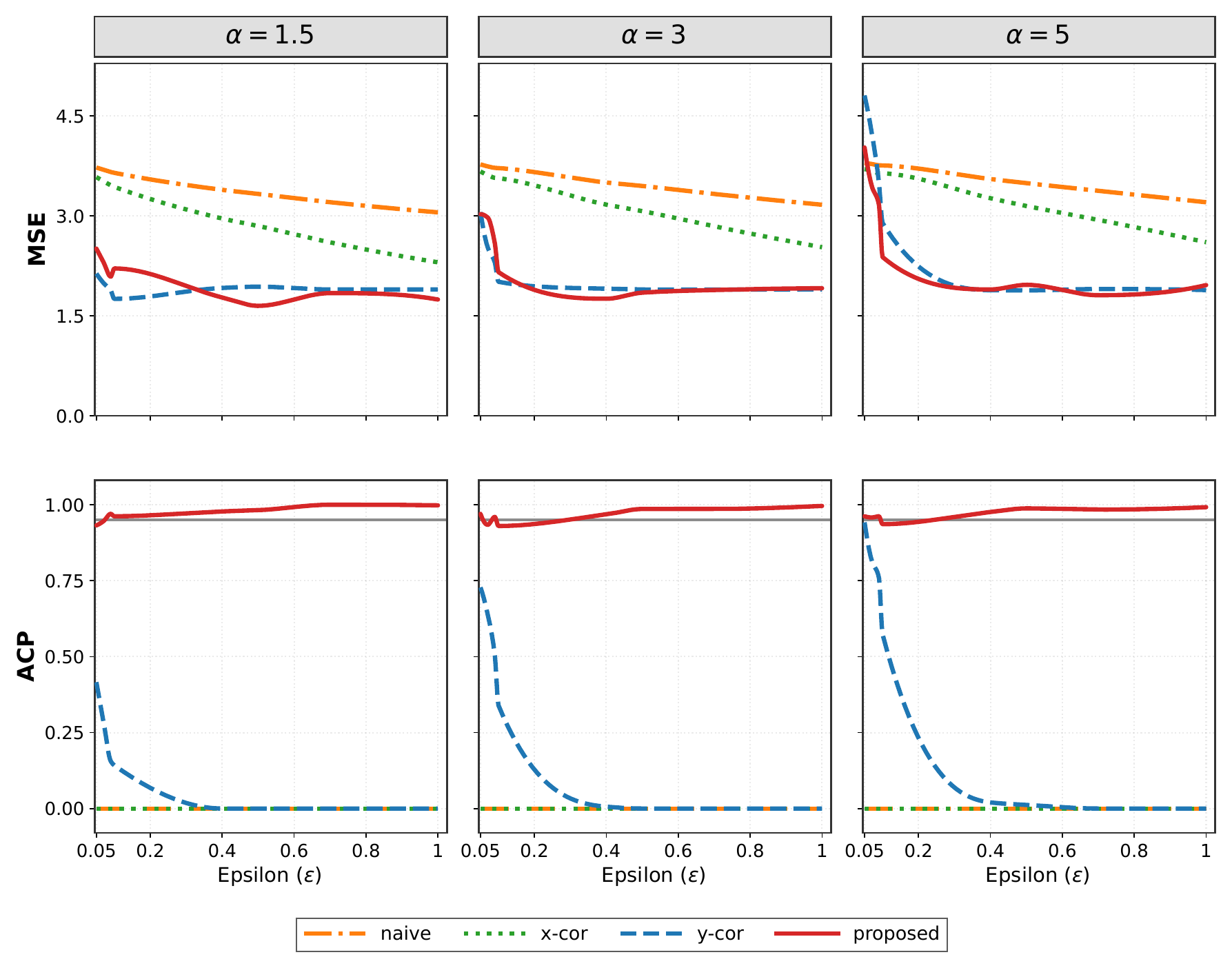}
    \caption{Results under $\rho=0.2$ correlated measurement errors}
    \label{fig:simau_pho0.2} 
\end{figure}

We further investigate the effect of misspecifying the measurement
error covariance. We generate measurement errors with pairwise
correlation $\rho=0.2$ while retaining the diagonal PCR approximation
during estimation. As shown in Figure~\ref{fig:simau_pho0.2}, the
proposed method maintains high coverage across the privacy settings
considered, with a modest increase in average MSE relative to the
independent-error design. Its average MSE is comparable to that of the
y-corrected estimator, but its empirical coverage is substantially
higher on average. The proposed method also yields wider confidence
intervals.

\section{Additional Statements}
\noindent\textbf{Computing infrastructure:}
We ran the experiments on a 64-bit virtual server running Ubuntu 24.04.4 LTS
with 18 virtual CPUs (Intel Core Processor, Broadwell) and approximately
94.3~GiB of RAM. We used no GPU acceleration. We implemented the experiments
in Jupyter notebooks with Python 3.12.3 and used Joblib 1.6.0 to run up to
18 worker processes, with one computational thread per worker.
The main dependencies were NumPy 2.5.4, SciPy 1.18.1, pandas 3.1.0,
scikit-learn 1.9.1, statsmodels 0.15.0, and Matplotlib 3.11.2.


\end{document}